\documentclass[amsmath]{aastex702}

\received{XXX}
\revised{XXX}
\accepted{XXX}
\submitjournal{ApJ}

\usepackage{multirow}
\usepackage{CJKutf8}

\newsavebox{\LiuComparisonCitation}
\newsavebox{\ShenarComparisonCitation}

\begin{document}

\title{Revisiting the Orbit and Companion Mass of LB-1 with \emph{Gaia} DR4 Epoch Astrometry}

\author[orcid=0000-0003-0936-7186,sname='Wen']{Shangyu Wen (\begin{CJK*}{UTF8}{gbsn}文尚宇\end{CJK*})}
\affiliation{Shanghai Astronomical Observatory, Chinese Academy of Sciences, 80 Nandan Road, Shanghai 200030, PR China.}
\affiliation{School of Astronomy and Space Sciences, University of Chinese Academy of Sciences, No. 19(A) Yuquan Road, Beijing 100049, PR China.}
\email[]{shangyuwen@shao.ac.cn}

\author[orcid=0000-0002-9346-0211,sname='Liao']{Shilong Liao (\begin{CJK*}{UTF8}{gbsn}廖石龙\end{CJK*})}
\affiliation{Shanghai Astronomical Observatory, Chinese Academy of Sciences, 80 Nandan Road, Shanghai 200030, PR China.}
\affiliation{School of Astronomy and Space Sciences, University of Chinese Academy of Sciences, No. 19(A) Yuquan Road, Beijing 100049, PR China.}
\email[show]{shilongliao@shao.ac.cn}

\author[orcid=0000-0003-0429-7748,sname='Lattanzi']{Mario Gilberto Lattanzi}
\affiliation{INAF -- Osservatorio Astrofisico di Torino, Via Osservatorio 20, 10025 Pino Torinese (TO), Italy}
\affiliation{Shanghai Astronomical Observatory, Chinese Academy of Sciences, 80 Nandan Road, Shanghai 200030, PR China.}
\email[]{mario.lattanzi@inaf.it}

\author[orcid=0000-0002-5303-0268,sname='Bucciarelli']{Beatrice Bucciarelli}
\affiliation{INAF -- Osservatorio Astrofisico di Torino, Via Osservatorio 20, 10025 Pino Torinese (TO), Italy}
\email[]{beatrice.bucciarelli@inaf.it}

\author[orcid=0000-0003-4369-3786,sname='Crosta']{Mariateresa Crosta}
\affiliation{INAF -- Osservatorio Astrofisico di Torino, Via Osservatorio 20, 10025 Pino Torinese (TO), Italy}
\email[]{mariateresa.crosta@inaf.it}

\author[orcid=0000-0002-8402-3220,sname='Qi']{Zhaoxiang Qi (\begin{CJK*}{UTF8}{gbsn}齐朝祥\end{CJK*})}
\affiliation{Shanghai Astronomical Observatory, Chinese Academy of Sciences, 80 Nandan Road, Shanghai 200030, PR China.}
\affiliation{School of Astronomy and Space Sciences, University of Chinese Academy of Sciences, No. 19(A) Yuquan Road, Beijing 100049, PR China.}
\email[]{zxqi@shao.ac.cn}

\correspondingauthor{Shilong Liao}

\begin{abstract}
    The nature of LB-1 remains under debate. LB-1 has been interpreted as a B star orbiting a black hole (BH), or as a stripped star orbiting a rapidly rotating Be star. We combined \emph{Gaia} DR4 epoch astrometry and 80 published radial velocities (RVs) to test whether LB-1 consists of a B star and a BH or a stripped star and a Be star. Assuming a dark companion and a primary-mass distribution centered on $8.2\,M_\odot$, we infer a companion mass of $6.962^{+0.341}_{-0.361}\,M_\odot$. This estimate lies near the lower end of the range inferred from DR3 astrometric excess noise and disfavors the originally proposed $68\,M_\odot$ black hole. Removing observations with large residuals raises the median companion mass by $1.2\%$, while neglecting the parallax zero-point correction raises it by $3.6\%$. In simulations using the scanning law of LB-1, omitting orbital motion lowers the fitted parallax by a median of $0.052$\,mas, comparable to the $0.046$\,mas difference between the DR4 catalog and orbital solution. For a luminous companion, different mass and flux ratios reproduce the same photocentric orbit, leaving the individual masses poorly constrained. Adopting the spectroscopic mass ratio $q=M_2/M_1=4.7\pm0.4$ yields $M_1=0.66^{+0.32}_{-0.14}\,M_\odot$ and $M_2=3.09^{+1.43}_{-0.59}\,M_\odot$, consistent with a stripped primary. RVs of both stars and an independent $G$-band flux ratio would tighten the mass constraints. Future spectra and stellar models could then test whether a Be star of the inferred mass reproduces the companion's spectrum and luminosity.
\end{abstract}

\keywords{\uat{Astrometric binary stars}{79} --- \uat{Black holes}{162} --- \uat{Orbital elements}{1177} --- \uat{Spectroscopic binary stars}{1557} --- \uat{Stellar masses}{1614} -- \uat{Gaia}{2360}}

\section{Introduction\label{sect:intro}}

Stellar mass is a fundamental parameter that governs stellar evolution and influences the formation of compact remnants \citep{2012ApJ...749...91F}. Binary systems are particularly valuable because their orbital motions allow dynamical mass measurements, providing important constraints on stellar evolution models \citep{2010A&ARv..18...67T}. The orbit of the visible star can reveal a companion that contributes negligible light. Combining astrometric and radial velocity (RV) observations can further constrain the orbital parameters and enable precise measurements of the unseen companion's mass \citep{2024A&A...686L...2G}.

LB-1 (\emph{Gaia} DR4 3425096028970503168, \emph{Gaia} DR3 3425096028968232832, LS V +22 25) is a spectroscopic binary with an orbital period of approximately 79 days. \citet{2019Natur.575..618L} estimated an evolutionary mass of $8.2^{+0.9}_{-1.2}\,M_\odot$ for the visible B-type star.
By interpreting the apparent antiphase RV variations of the H$\alpha$ emission-line wings as tracing the orbital motion of an unseen companion, and combining them with the RV of the visible star, they inferred an unusually massive black hole (BH) companion of $68^{+11}_{-13}\,M_\sun$.
The formation of such a massive black hole at approximately solar metallicity would challenge stellar-evolution models.
This interpretation also required a greater distance than that inferred from the \emph{Gaia} DR2 parallax, which \citet{2019Natur.575..618L} suggested could be affected by binary orbital motion.
\citet{2020MNRAS.495.2786E} argued that a parallax bias of the required magnitude was unlikely and favored models with a 4--7\,$M_\odot$ BH.

Much of the disagreement over the BH mass concerned the origin of the H$\alpha$ wing velocities. \citet{2020MNRAS.493L..22E} and \citet{2020Natur.580E..11A} showed that a nearly stationary H$\alpha$ emission component superposed on the Doppler-shifted stellar absorption profile could reproduce the apparent RV variations.
They further suggested that the H$\alpha$ emission originated primarily from circumbinary material.
In response, \citet{2020Natur.580E..16L} argued that the observed H$\alpha$ profile could contain multiple emission and absorption components originating from different regions of the system.
For a visible star of $5$--$8\,M_\odot$, they continued to favor a BH mass of $23$--$65\,M_\odot$, while allowing lower masses.
The inferred companion mass also depends on the mass assigned to the visible star. \citet{2020A&A...634L...7S} suggested a mass of $3$--$5\,M_\odot$ for the B star, corresponding to a minimum dark-companion mass of approximately $4$--$5\,M_\odot$.
\citet{2020A&A...633L...5I} instead suggested the visible star could be a stripped helium star with $1.1\pm0.5\,M_\odot$, reducing the minimum companion mass to $2$--$3\,M_\odot$.

Spectral disentangling suggested a luminous companion.
\citet{2020A&A...639L...6S} interpreted the primary as a stripped star and the secondary as a rapidly rotating Be star. They measured a mass ratio of $q=M_2/M_1=4.7\pm0.4$. Adopting $M_2=7\pm2\,M_\odot$ for the Be star from its spectral type, they inferred $M_1=1.5\pm0.4\,M_\odot$ for the stripped primary.
Near-infrared Paschen emission-line velocities suggested a similar mass ratio of $q\simeq4$--8 \citep{2020ApJ...900...42L}.
Spectroscopic luminosity estimates combined with the \emph{Gaia} EDR3 parallax further favored the presence of two luminous components \citep{2021ApJS..253...22X}.

The two interpretations give different fits to the optical and ultraviolet spectra.
In Hubble Space Telescope spectra, \citet{2021A&A...649A.167L} found that the B-star+BH model better reproduced the ultraviolet spectrum and the Be+stripped-star model better reproduced the optical spectrum.
In the B-star+BH model, they derived a spectroscopic mass of $5.2^{+1.8}_{-1.4}\,M_\odot$ for the B star and estimated a BH mass of approximately $21\,M_\odot$. In the Be+stripped-star model, the spectroscopic masses were $0.8^{+0.5}_{-0.3}\,M_\odot$ for the stripped star and $3.4^{+3.5}_{-1.8}\,M_\odot$ for the Be star.
Subsequent H$\alpha$ modeling suggested that emission from material around both components may be required to reproduce the observed line-profile variations \citep{2022A&A...660A..17H}.
\citet{2025RAA....25e5015S} found that the B-star+BH hypothesis remained compatible with the X-ray non-detection under a wind-fed accretion model.
VLTI/GRAVITY observations found no evidence for a distant third component \citep{2025A&A...694A.172R}.

Astrometry offers an independent way to constrain the component masses. The primary's RVs determine the spectroscopic mass function, which depends on both masses and the orbital inclination. For an adopted primary mass, the RVs alone give a lower bound on the companion mass. Measuring the inclination fixes the companion mass for that choice of primary. Before \emph{Gaia} DR4 epoch astrometry became available, \citet{2026A&A...710A.398L} combined the DR3 astrometric excess noise with the spectroscopic orbit of LB-1. For a dark companion they obtained $0.38\leq\sin i\leq0.83$. With the primary mass of $M_1=8.2\,M_\odot$ adopted by \citet{2019Natur.575..618L}, this corresponds to a companion mass of approximately $7$--$29\,M_\odot$ and a mass ratio $q=M_2/M_1$ of approximately $0.85$--$3.54$.

Neither the \emph{Gaia} DR3 nor the DR4 catalog provides an astrometric orbital solution for LB-1. Its renormalized unit weight error, \texttt{ruwe}, is approximately 1.22 in DR3 and 1.07 in DR4, indicating a good fit of the single-star astrometric model in both data releases.

\emph{Gaia} DR4 provides epoch astrometry and epoch RVs\footnote{\url{https://www.cosmos.esa.int/web/gaia/dr4}}, enabling a targeted orbital analysis of LB-1 beyond the constraints derived from DR3 summary statistics. We fitted the individual astrometric measurements of LB-1 jointly with published RVs to determine its orbit. We then inferred the companion mass for a range of adopted primary masses under the dark-companion assumption and fitted both component masses when the companion contributes light.

This paper proceeds as follows. Sect.~\ref{sect:data} describes the data and their preparation. Sect.~\ref{sect:results} presents the baseline orbital solutions and mass estimates, tests their sensitivity to data selection, and compares them with published solutions. Sect.~\ref{sect:discussion} examines the sensitivity of the inferred masses to the parallax zero-point offset (PZPO) correction, the effect of unmodeled orbital motion on the single-star parallax, and the dependence of the mass estimates on the adopted primary mass and companion flux. Sect.~\ref{sect:concl} summarizes the results. Appendix~\ref{appx:orb_fit} gives the likelihood, priors, and luminous-companion model. Appendices~\ref{appx:iter_history} and \ref{appx:posteriors} give the filtering history and posterior distributions, and Appendix~\ref{appx:robust_check} compares the baseline fits across different sampling algorithms.

\section{Data\label{sect:data}}

We used \emph{Gaia} DR4 along-scan (AL) epoch astrometry with published RVs. In both the dark- and luminous-companion models, component 1 is the primary traced by the RVs, and component 2 is its companion.

\subsection{Gaia epoch astrometry}

The \emph{Gaia} DR4 epoch astrometry contains 650 CCD transits, 530 of which have \texttt{used\_by\_agis\_al=true} and were therefore retained. These observations span 4.625 years, from 2015-02-26 to 2019-10-12. Each retained transit provides an AL abscissa $\eta_j$, uncertainty $\sigma_{{\rm AL},j}$, scan position angle $\psi_j$, and AL parallax factor $\Pi_j$. The AL uncertainties range from 0.041\,mas to 0.209\,mas, with a median of 0.077\,mas. For LB-1, the DR4 catalog also provides a tentative parallax bias of $\varpi_{\rm zp}=-0.0568\,$mas.

We expressed the barycentrically corrected observation times as TCB Julian dates:
\begin{align}
    t_j = 2455197.5 + \frac{\texttt{obs\_time\_tcb}+\texttt{obs\_time\_bary\_corr}}{86400\times 10^9},
\end{align}
where \texttt{obs\_time\_tcb} and \texttt{obs\_time\_bary\_corr} are input quantities expressed in nanoseconds from J2010.0 TCB \citep{GaiaDR4PreliminaryDataModel}. All fits in this paper used the DR4 reference epoch $t_{\mathrm{ref}}={\rm J2017.5}=2457936.875$ in $\mathrm{BJD}_{\rm TCB}$.

\subsection{Radial velocities}

The RV data come from two studies. \citet{2019Natur.575..618L} provides 54 measurements from LAMOST, GTC, and Keck between 2016-11-07 and 2018-04-26. \citet{2020A&A...639L...6S} provides 26 further measurements, comprising 24 HERMES and two FEROS observations between 2019-12-04 and 2020-03-12. The velocities of \citet{2020A&A...639L...6S} are barycentrically corrected. \citet{2019Natur.575..618L} did not specify the velocity frame. Since the LAMOST reduction pipeline applies heliocentric correction to its spectra \citep{2015RAA....15.1095L}, we treated the RVs from \citet{2019Natur.575..618L} as heliocentric and converted them to the barycentric frame. We also checked the 17 \emph{Gaia} DR4 RV observations of LB-1 and excluded them because all had \texttt{rv\_validity\_flag=False}.

The two RV datasets require different time conversions. Since \citet{2019Natur.575..618L} provides only the observation dates without specifying the observation times, we assigned 00:00:00 UTC on the corresponding dates and converted to $\mathrm{BJD}_{\rm TCB}$. The resulting timing uncertainty is at most one day, or about 1/79 or an orbital period. \citet{2020A&A...639L...6S} reported epochs in HJD without sepcifying the time scale. We assumed UTC as their time scale and converted to $\mathrm{BJD}_{\rm TCB}$. The difference among the time scales is at most one minute, which is much shorter than the orbital period.

\section{Results\label{sect:results}}

We first assumed negligible companion flux, so the photocentric semi-major axis $a_0$ equals the primary's semi-major axis $a_1$. The luminous-companion assumption is discussed in Sect.~\ref{sect:lum_comp}.
The \texttt{ast} model fits the 530 AL measurements with the AL forward model in Eq.~(D.2) of \citet{2026A&A...715A..50W}. We accounted for the PZPO by replacing the parallax contribution to the AL model $\varpi\Pi_{j}$ with $\left(\varpi+\varpi_{\rm zp}\right)\Pi_j$, where $\varpi$ is the physical parallax and $\varpi_{\rm zp}\approx-0.0568$\,mas is the \texttt{tentative\_parallax\_bias} of LB-1 provided in the DR4 catalog. Sect.~\ref{sect:pzpo} examines the effect of omitting it.

The \texttt{ast+rv} model adds the 80 RVs and predicts the RV semi-amplitude from the orbital elements and parallax. The RV model \citep{2025A&A...693A.124G} shares $P$, $e$, $\omega$, and $\phi$ with the astrometric orbit, where $\phi$ is the mean anomaly at the reference epoch $\mathrm{BJD}_{\rm TCB}=2457936.875$. We held $\varpi_{\rm zp}$ fixed and fitted $\varpi$ jointly with other parameters, and used the physical parallax to convert the angular semi-major axis to the physical semi-major axis and to predict the RV semi-amplitude through Eq.~\eqref{eq:rv_amplitude}. Unless otherwise stated, all orbital fits involving astrometry include this correction.

Sect.~\ref{sect:iter} tests how the orbit changes when observations with large residuals are removed. In Sect.~\ref{sect:consistency_check}, we compare a five-parameter astrometric fit (\texttt{5p}) with the catalog solution and an RV-only fit (\texttt{rv}) with the published spectroscopic orbits.

We sampled the posterior distributions with \texttt{Octofitter} \citep{2023AJ....166..164T} and verified the fitting pipeline on \emph{Gaia} BH1--3 (Wen \& Liao in prep.). Appendix~\ref{appx:orb_fit} gives the likelihood, priors, and the luminous-companion model. Unless stated otherwise, the tables give posterior medians and central 68\% intervals.

\subsection{Baseline orbital solutions\label{sect:orb_sol}}

\begin{deluxetable}{ll|cc}
    \tabletypesize{\small}
    \tablewidth{0pt}
    \tablecaption{Baseline orbital solutions.\label{tab:orb_sol}}
    \tablehead{Parameter & Unit & \texttt{ast} solution & \texttt{ast+rv} solution}
    \startdata
        $\Delta\alpha^{\ast}$ & mas & $0.011^{+0.017}_{-0.018}$ & $-0.002^{+0.013}_{-0.013}$ \\
$\Delta\delta$ & mas & $-0.038^{+0.011}_{-0.011}$ & $-0.046^{+0.008}_{-0.008}$ \\
$\mu_{\alpha^{\ast}}$ & mas/yr & $0.119^{+0.010}_{-0.010}$ & $0.115^{+0.009}_{-0.009}$ \\
$\mu_\delta$ & mas/yr & $-1.882^{+0.007}_{-0.007}$ & $-1.880^{+0.007}_{-0.006}$ \\
$\varpi$\tablenotemark{a} & mas & $0.421^{+0.015}_{-0.015}$ & $0.420^{+0.014}_{-0.015}$ \\
$J_{\rm AL}$ & mas & $0.102^{+0.005}_{-0.005}$ & $0.103^{+0.005}_{-0.005}$ \\
\hline
$P$ & day & $78.761^{+0.261}_{-0.288}$ & $78.806^{+0.016}_{-0.016}$ \\
$\phi$ & rad & $4.107^{+2.006}_{-1.911}$ & $5.055^{+0.716}_{-0.587}$ \\
$e$ & --- & $0.075^{+0.076}_{-0.051}$ & $0.011^{+0.007}_{-0.007}$ \\
$a_0$ & mas & $0.113^{+0.022}_{-0.022}$ & $0.172^{+0.007}_{-0.007}$ \\
$\omega$ & rad & $0.378^{+1.892}_{-1.986}$ & $2.611^{+0.587}_{-0.719}$ \\
$\cos i$ & --- & $-0.599^{+0.137}_{-0.186}$ & $-0.356^{+0.050}_{-0.047}$ \\
$\Omega$\tablenotemark{b} & rad & $1.516^{+0.242}_{-0.210}$ & $4.667^{+0.065}_{-0.065}$ \\
\hline
$\gamma$ & km/s & --- & $29.160^{+0.257}_{-0.246}$ \\
$J_{\rm RV}$ & km/s & --- & $1.386^{+0.284}_{-0.261}$ \\
\hline
$f_M$ & $M_\odot$ & $0.416^{+0.285}_{-0.195}$ & $1.475^{+0.098}_{-0.085}$ \\
$M_2$\tablenotemark{c} & $M_\odot$ & $3.910^{+1.022}_{-0.903}$ & $6.962^{+0.341}_{-0.361}$ \\
$q$\tablenotemark{c} & --- & $0.483^{+0.125}_{-0.112}$ & $0.855^{+0.045}_{-0.038}$ \\
\hline
$F_2$ & --- & $20.734$ & $23.983$ \\
$\mathrm{BIC}$ & --- & $-576.838$ & $-190.767$ \\

    \enddata

    \tablenotetext{a}{Physical parallaxes obtained with the PZPO correction of $-0.0568$\,mas.}
    \tablenotetext{b}{The longitude of the ascending node $\Omega$ spans $[0,\pi)$ in \texttt{ast} and $[0,2\pi)$ in \texttt{ast+rv}.}
    \tablenotetext{c}{The estimates of the secondary mass $M_2$ and the mass ratio $q$ use the primary mass distribution of \citet{2019Natur.575..618L} under the dark-companion assumption $a_1=a_0$.}
\end{deluxetable}

Table~\ref{tab:orb_sol} summarizes the baseline \texttt{ast} and \texttt{ast+rv} solutions. Both baseline fits recover a period consistent with the approximately 79-day spectroscopic orbit and give similar parallaxes and proper motions (Table~\ref{tab:orb_sol}). Appendix~\ref{appx:likelihood} defines the goodness-of-fit statistic $F_2$ and the Bayesian information criterion (BIC).

\begin{figure}[!h]
    \centering
    \includegraphics[width=0.9\linewidth]{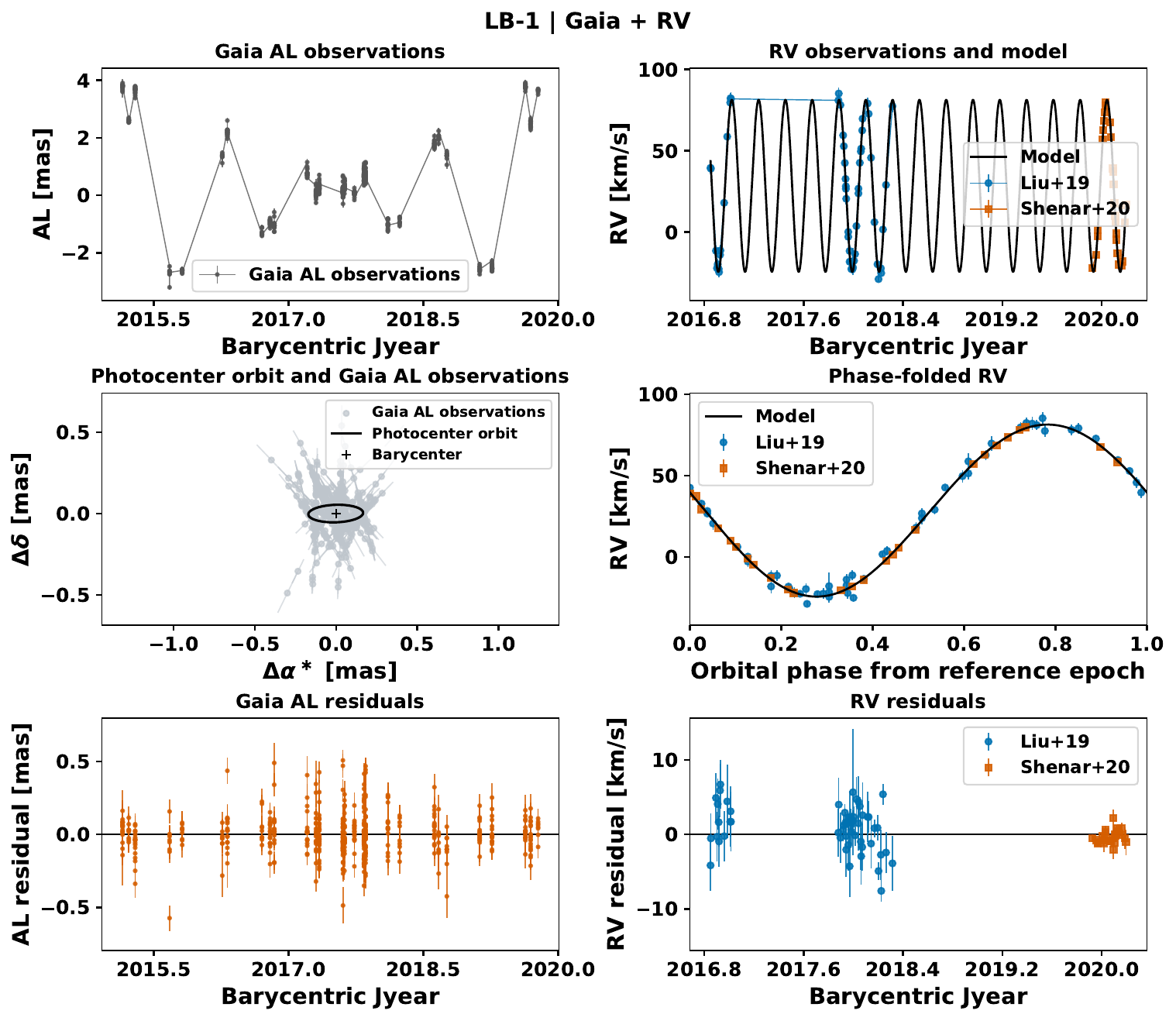}
    \caption{Baseline \texttt{ast+rv} fit. The upper panels show the \emph{Gaia} DR4 epoch astrometry and published RVs. The middle panels show the projected orbit and phase-folded RV curve. The model curves use the retained posterior sample with the highest likelihood. The lower panels show the observed values minus the predictions from that sample. Blue and orange RV measurements are from \citet{2019Natur.575..618L} and \citet{2020A&A...639L...6S}, respectively.}
    \label{fig:ast_rv_baseline_diagnostics}
\end{figure}

The RVs favor a larger photocentric orbit closer to edge-on. The photocentric semi-major axis $a_0$ increases from $0.113$\,mas in \texttt{ast} to $0.172$\,mas in \texttt{ast+rv}, and $\cos i$ changes from $-0.599$ to $-0.356$. This raises $\sin i$ from approximately 0.80 to 0.93. With the parallax close to 0.42\,mas in both fits, the increases in $a_0$ and $\sin i$ both raise the predicted primary RV semi-amplitude,
\begin{align}
    \frac{K_1}{\mathrm{km/s}}=\frac{149597870.7}{86400}\frac{2\pi}{(P/\mathrm{day})}\frac{a_1}{\varpi}\frac{\sin i}{\sqrt{1-e^2}}.
    \label{eq:rv_amplitude}
\end{align}
For a dark companion, $a_1=a_0$. Substituting the parameter medians into Eq.~\eqref{eq:rv_amplitude} gives an RV semi-amplitude $K_1$ of approximately $30$\,km/s for \texttt{ast} and $53$\,km/s for \texttt{ast+rv}. The larger $a_0$ and $\sin i$ in the \texttt{ast+rv} fit bring the predicted RV semi-amplitude into agreement with the RV observations. Adding the RVs also narrows the posterior distributions of $\Omega$ and $\cos i$ by approximately a factor of three. Fig.~\ref{fig:ast_rv_baseline_diagnostics} shows the fitted \texttt{ast+rv} orbit and residuals, and Appendix~\ref{appx:posteriors} shows the posterior distributions.

\subsection{Mass function and companion mass\label{sect:baseline_mass}}

Kepler's third law gives the mass function
\begin{align}
    f_{M}=\frac{(a_0/\varpi)^3}{(P/{\rm yr})^2}M_\odot=(M_1+M_2)\left|\frac{q}{1+q}-\frac{f}{1+f}\right|^3,
    \label{eq:mass_func}
\end{align}
where $q=M_2/M_1$ is the mass ratio, and $f=\mathcal{F}_2/\mathcal{F}_1$ is the flux ratio in the \emph{Gaia} $G$-band. For a dark companion, $f=0$ and $f_M=M_2^3/(M_1+M_2)^2$. We obtain $f_{M,\rm ast}=0.416^{+0.285}_{-0.195}\,M_\odot$ from \texttt{ast} and $f_{M,\rm ast+rv}=1.475^{+0.098}_{-0.085}\,M_\odot$ from \texttt{ast+rv}. Because $f_M\propto(a_0/\varpi)^3$, the larger semi-major axis in the \texttt{ast+rv} solution produces a larger mass function.

\begin{figure}[!h]
    \centering
    \includegraphics[width=0.9\linewidth]{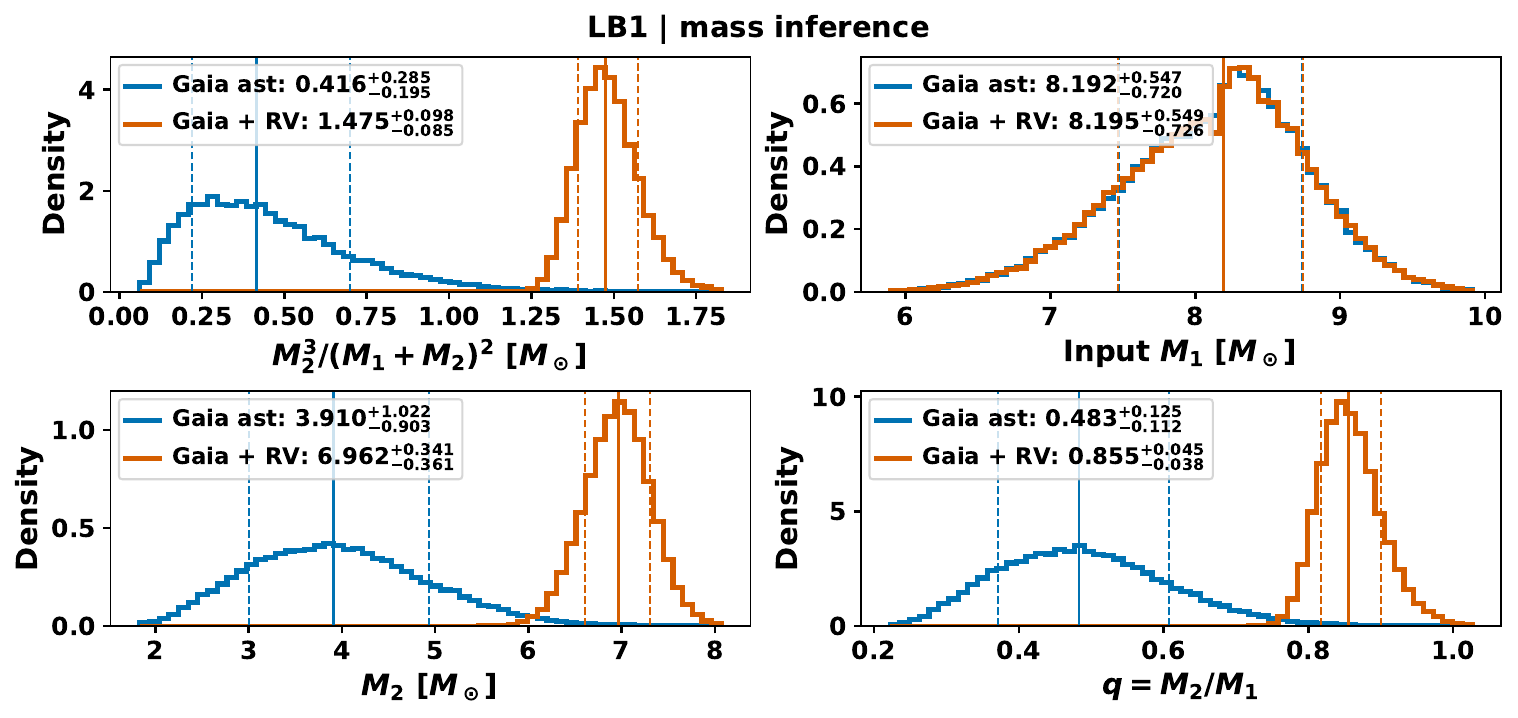}
    \caption{Mass distributions for the baseline \texttt{ast} and \texttt{ast+rv} solutions, assuming negligible companion flux. The upper panels show the mass function and the primary-mass distribution adopted from \citet{2019Natur.575..618L}. The lower panels show the inferred companion mass and mass ratio.}
    \label{fig:masses}
\end{figure}

To infer $M_2$ from $f_M$, we adopted the primary mass $M_1=8.2^{+0.9}_{-1.2}\,M_\odot$ of \citet{2019Natur.575..618L} for comparison with their original interpretation of LB-1. We represented their 90\% confidence interval by an asymmetric distribution with 5th, 50th, and 95th percentiles of 7.0, 8.2, and $9.1\,M_\odot$. For each of the \texttt{ast} and \texttt{ast+rv} models, we drew 50,000 sets of $a_0,\varpi,P$ from the orbital posterior. We paired each set with an independent draw of $M_1$ and solved Eq.~\eqref{eq:mass_func} with $f=0$, obtaining
\begin{align}
    \begin{split}
        M_{2,\rm ast}=3.910^{+1.022}_{-0.903}\,M_\odot,&\qquad q_{\rm ast}=0.483^{+0.125}_{-0.112}; \\
        M_{2,\rm ast+rv}=6.962^{+0.341}_{-0.361}\,M_\odot,&\qquad q_{\rm ast+rv}=0.855^{+0.045}_{-0.038}
    \end{split}
\end{align}
The central 68\% interval for the \texttt{ast+rv} companion mass is approximately $6.6$--$7.3\,M_\odot$ (Fig.~\ref{fig:masses}). Sect.~\ref{sect:m1_dependence} gives the masses for other choices of primary mass. Sect.~\ref{sect:lum_comp} considers the effect of companion light on the photocentric orbit.

Using the \emph{Gaia} DR3 astrometric excess noise, \citet{2026A&A...710A.398L} obtained lower and upper companion-mass limits of $7.4^{+0.7}_{-0.9}\,M_\odot$ and $28.7^{+3.9}_{-4.7}\,M_\odot$ for a dark companion and a primary of $8.2\,M_\odot$. Our \texttt{ast+rv} estimate of $6.962^{+0.341}_{-0.361}\,M_\odot$ overlaps the uncertainty interval on their lower limit. The \emph{Gaia} DR4 epoch astrometry provides additional information, allowing the joint fit to place a tighter constraint on the companion mass.

\subsection{Sensitivity to residual filtering\label{sect:iter}}

We tested the sensitivity of the baseline solutions to observations with large residuals by refitting after successive cuts on the standardized residual
\begin{align}
    z_j=\frac{y_j-p_j(\boldsymbol\Theta)}{\sqrt{\sigma_j^2+J_d^2}},
    \label{eq:residual_clip}
\end{align}
where $y_j$ is the measurement and $p_j(\boldsymbol{\Theta})$ is the prediction from the retained posterior sample with the highest likelihood. The denominator accounts for the measurement uncertainty $\sigma_j$ and the astrometric or RV jitter $J_d$ defined in Appendix~\ref{appx:likelihood}. The RV uncertainties span from 0.1 to 8.5\,km/s.

Starting from each unfiltered solution in Sect.~\ref{sect:orb_sol}, we removed observations with $|z_j|>3$ and refitted the remaining data. Previously excluded measurements remained excluded. We repeated the cut on the retained measurements until all satisfied the threshold, allowing at most five rounds.

The first round removed nine AL observations from the \texttt{ast} fit and ten AL observations and three RVs from the \texttt{ast+rv} fit. The iterations finished after two rounds for \texttt{ast} fit and five rounds for \texttt{ast+rv} fit. The final \texttt{ast} fit retained 513 AL measurements, while the \texttt{ast+rv} fit retained 512 AL measurements and 76 RVs. Table~\ref{tab:iter_history} lists the iteration history.

In the \texttt{ast+rv} fit, filtering reduces the astrometric jitter $J_{\rm AL}$ from 0.103 to 0.072\,mas and the RV jitter $J_{\rm RV}$ from 1.386 to 0.214\,km/s. The eccentricity decreases from 0.011 to 0.003. For such a nearly circular orbit, the argument of periastron $\omega$ and the phase relative to periastron $\phi$ are individually weakly determined. Their sum, the mean longitude at the reference epoch, remains constrained at $\lambda=1.3560^{+0.0099}_{-0.0097}$\,rad. The orbital models sample $\lambda$, as described in Appendix~\ref{appx:orb_fit}.

Filtering the \texttt{ast} data gives a companion mass of $3.683^{+0.813}_{-0.678}\,M_\odot$ and a mass function of $f_M=0.360^{+0.206}_{-0.136}\,M_\odot$. In the \texttt{ast+rv} fit, the parallax decreases by a larger fraction than the angular semi-major axis, so the physical semi-major axis increases slightly. The resulting $f_M=1.513^{+0.084}_{-0.075}\,M_\odot$ gives $M_2=7.047^{+0.322}_{-0.353}\,M_\odot$. Relative to the unfiltered fits, the median companion masses change by approximately $-5.8\%$ and $+1.2\%$, respectively. Both changes lie within the uncertainties.

\subsection{Reproduction of existing solutions\label{sect:consistency_check}}

We fitted a five-parameter astrometric model (\texttt{5p}) by weighted least squares with PZPO uncorrected. The fit reproduces the \emph{Gaia} DR4 catalog position, proper motions, and parallax (Table~\ref{tab:reprod_check}). Fitting the RVs alone (\texttt{rv}) gives a period and semi-amplitude consistent with the published spectroscopic orbits. The small eccentricity leaves the phase relative to periastron, $\phi$, weakly constrained.

\sbox{\LiuComparisonCitation}{\small\citet{2019Natur.575..618L}}
\sbox{\ShenarComparisonCitation}{\small\citet{2020A&A...639L...6S}}
\begin{deluxetable*}{ll|ccc}
    \tabletypesize{\small}
    \tablewidth{0pt}
    \tablecaption{
        Comparison of the \texttt{5p} and \texttt{rv} fits with \emph{Gaia} DR4 and published RV solutions.
        \label{tab:reprod_check}
    }
    \tablehead{
        \multicolumn{5}{c}{Astrometry}\\
        \hline
        Parameter & Unit & \multicolumn{2}{c}{\emph{Gaia} DR4} & This work \texttt{5p}
    }

    \tablecolumns{5}
    \startdata
    $\Delta\alpha^{\ast}$ & mas & \multicolumn{2}{c}{$0.000\pm0.011$\tablenotemark{a}} & $-0.001\pm0.007$\\
    $\Delta\delta$ & mas & \multicolumn{2}{c}{$0.000\pm0.007$\tablenotemark{a}} & $-0.001\pm0.004$\\
    $\mu_{\alpha^\ast}$ & mas/yr & \multicolumn{2}{c}{$0.125\pm0.009$} & $0.127\pm0.005$\\
    $\mu_\delta$ & mas/yr & \multicolumn{2}{c}{$-1.888\pm0.006$} & $-1.888\pm0.004$\\
    $\varpi$\tablenotemark{b} & mas & \multicolumn{2}{c}{$0.319\pm0.013$} & $0.315\pm0.007$\\
    \hline
    $F_2$ & --- & \multicolumn{2}{c}{---} & $24.533$\\
    $\mathrm{BIC}$ & --- & \multicolumn{2}{c}{---} & $78.993$\\
    \cutinhead{Radial velocities}
    Parameter & Unit & \usebox{\LiuComparisonCitation}\tablenotemark{c} & \usebox{\ShenarComparisonCitation} & This work \texttt{rv}\\
    \hline
    $P$ & day & $78.9\pm0.3$ & $78.8\pm0.01$ & $78.808^{+0.016}_{-0.016}$\\
    $K_1$ & km/s & $52.8\pm0.7$ & $52.94\pm0.13$ & $52.886^{+0.357}_{-0.361}$\\
    $e$ & --- & $0.03\pm0.01$ & fixed at 0 & $0.011^{+0.007}_{-0.007}$\\
    $\omega$ & rad & --- & --- & $2.567^{+0.598}_{-0.714}$\\
    $\phi$ & rad & --- & --- & $5.100^{+0.713}_{-0.596}$\\
    $\gamma$ & km/s & $28.7\pm0.5$ & $28.74\pm0.09$ & $29.175^{+0.260}_{-0.248}$\\
    $J_{\rm RV}$ & km/s & --- & --- & $1.393^{+0.282}_{-0.261}$\\
    \hline
    $F_2$ & --- & --- & --- & $11.827$\\
    $\mathrm{BIC}$ & --- & --- & --- & $393.202$\\
    \enddata

    \tablenotetext{a}{Zero offsets denote the catalog coordinates, and the associated errors are the catalog positional uncertainties.}
    \tablenotetext{b}{Both the DR4 catalog parallax and our \texttt{5p}-fitted parallax are quoted without the zero-point correction.}
    \tablenotetext{c}{The uncertainties quoted from \citet{2019Natur.575..618L} correspond to 90\% confidence intervals.}
\end{deluxetable*}

\section{Discussion\label{sect:discussion}}

The baseline companion-mass estimate in Sect.~\ref{sect:baseline_mass} depends on the parallax and the adopted primary mass and assumes negligible companion flux. The PZPO correction, the primary-mass constraint, and the inclusion of companion flux each affect the inferred mass.

\subsection{Sensitivity to the parallax zero-point offset\label{sect:pzpo}}

The baseline orbital solutions adopt the PZPO of $-0.0568$\,mas provided in the DR4 catalog. To assess the sensitivity of the inferred companion mass to this calibration, we repeated the \texttt{ast+rv} fit with $\varpi_{\rm zp}=0$. Table~\ref{tab:pzpo} compares the solutions with and without the PZPO correction.

\begin{deluxetable*}{ll|cc}
    \tablewidth{0pt}
    \tablecaption{Sensitivity of the \texttt{ast+rv} solution to the PZPO correction.\label{tab:pzpo}}
    \tablehead{Parameter & Unit & Baseline (Sect.~\ref{sect:orb_sol}) & Without PZPO correction}

    \tablecolumns{4}
    \startdata
    $\varpi_{\rm zp}$ (adopted) & mas & $-0.0568$ & $0$\\
    $\varpi$ & mas & $0.420^{+0.014}_{-0.015}$ & $0.364^{+0.014}_{-0.014}$ \\
    $a_0$ & mas & $0.172^{+0.007}_{-0.007}$ & $0.153^{+0.007}_{-0.007}$ \\
    $P$ & day & $78.806^{+0.016}_{-0.016}$ & $78.807^{+0.016}_{-0.015}$ \\
    $\cos i$ & --- & $-0.356^{+0.050}_{-0.047}$ & $-0.411^{+0.054}_{-0.050}$ \\
    \hline
    $f_M$ & $M_\odot$ & $1.475^{+0.098}_{-0.085}$ & $1.589^{+0.137}_{-0.114}$ \\
    $M_2$ & $M_\odot$ & $6.962^{+0.341}_{-0.361}$ & $7.215^{+0.400}_{-0.401}$ \\
    \hline
    $F_2$ & --- & $23.983$ & $25.188$ \\
$\mathrm{BIC}$ & --- & $-190.767$ & $-194.933$ \\

    \enddata
\end{deluxetable*}

Without the PZPO correction, the joint fit gives $\varpi=0.364^{+0.014}_{-0.014}$\,mas and $a_0=0.153^{+0.007}_{-0.007}$\,mas. The mass function increases to $1.589^{+0.137}_{-0.114}\,M_\odot$, yielding a companion mass of $7.215^{+0.400}_{-0.401}\,M_\odot$ for the primary-mass distribution adopted from \citet{2019Natur.575..618L}. The median companion mass increases by $0.253\,M_\odot$, or 3.6\%, relative to the baseline solution. This change is smaller than the uncertainty of the baseline mass estimate.

The PZPO correction should be incorporated into the forward model of a joint astrometric and RV fit. Applying the correction to the fitted parallax alone would increase $\varpi$ from 0.364 to 0.421\,mas while leaving the angular semi-major axis and inclination unchanged. The predicted RV semi-amplitude would consequently decrease from 52.9 to 45.7\,km/s through Eq.~\eqref{eq:rv_amplitude}, inconsistent with the RVs. Since $f_M\propto(a_0/\varpi)^3$ at fixed $P$, the inferred mass function would decrease by 35.2\% to $1.030^{+0.089}_{-0.076}\,M_\odot$. When the correction is included in the forward model, the angular semi-major axis increases from 0.153 to 0.172\,mas, largely compensating for the increase in parallax. The physical semi-major axis, $a_0^{\prime}=a_0/\varpi$, therefore decreases only slightly, from approximately 0.42 to 0.41\,AU, while the inclination adjusts to preserve the RV semi-amplitude. The mass function decreases by only 7.2\%. Applying the correction after the fit would thus produce nearly five times the fractional change in the mass function obtained with the forward-model correction.

\subsection{Parallax shift from an omitted orbit\label{sect:orb_plx_diff}}

The DR4 catalog parallax of 0.319\,mas and our \texttt{5p} fitted parallax of 0.315\,mas are both smaller than the uncorrected \texttt{ast+rv} fitted parallax of 0.364\,mas obtained in Sect.~\ref{sect:pzpo}. To isolate the effect of orbital motion, we omitted the PZPO correction in this section.

A five-parameter fit can absorb part of an orbital motion into position, proper motion, and parallax \citep{2020MNRAS.495..321P,2025AJ....169..211D}. To quantify this effect for LB-1, we simulated its astrometric orbit at the observed epochs and fitted the simulated data with \texttt{5p}. In each of 10,000 simulations, we added an orbit drawn from the PZPO-uncorrected \texttt{ast+rv} posterior to the DR4 five-parameter solution. We used the 530 AL epochs with their scan angles and parallax factors, adding independent Gaussian noise drawn with the uncertainty of each measurement. We then fitted the simulated data with \texttt{5p} and measured the parallax shift
\begin{align}
    \Delta\varpi=\varpi_{\rm 5pfit}-\varpi_{\rm DR4}
\end{align}
relative to the input catalog parallax $\varpi_{\rm DR4}$.

\begin{figure}[!h]
    \centering
    \includegraphics[width=0.5\linewidth]{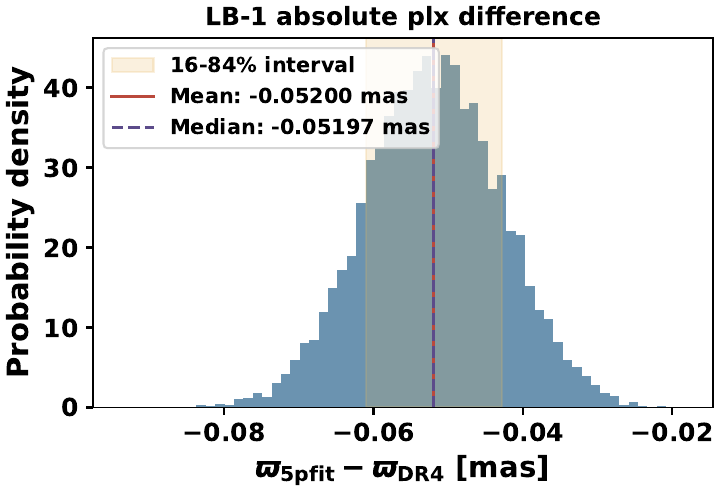}
    \caption{Parallax shift $\varpi_{\rm 5pfit}-\varpi_{\rm DR4}$ from 10,000 simulations. Each simulation combined the \emph{Gaia} DR4 catalog solution with a set of orbital elements drawn from the PZPO-uncorrected \texttt{ast+rv} posterior and used the original scanning law, and then refitted the simulated AL abscissae with the \texttt{5p} model to obtain $\varpi_{\rm 5pfit}$.}
    \label{fig:plx_orb_test}
\end{figure}

Omitting the orbit shifts the fitted parallax by a median of $-0.05197$\,mas, with a central 68\% interval of $[-0.06098,-0.04285]$\,mas (Fig.~\ref{fig:plx_orb_test}). The DR4 catalog parallax and our \texttt{5p} parallax differ from the PZPO-uncorrected \texttt{ast+rv} fitted parallax by -0.046 and -0.049\,mas, respectively. Both differences fall within the simulated interval, indicating that unmodeled orbital motion can account for the parallax discrepancy.

\subsection{Dependence on the primary mass\label{sect:m1_dependence}}

\begin{figure}[!h]
    \centering
    \includegraphics[width=0.5\linewidth]{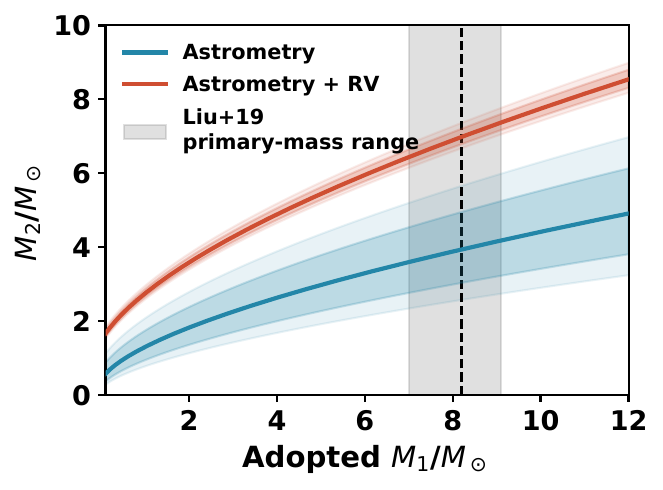}
    \caption{Companion mass versus adopted primary mass under the dark-companion assumption. Curves show posterior medians of the $M_2$ distribution. Darker and lighter bands enclose central 68\% and 90\% intervals. The grey region marks the $7.0$--$9.1\,M_\odot$ primary-mass interval adopted from \citet{2019Natur.575..618L}.}
    \label{fig:m1_depencence}
\end{figure}

Under the dark-companion assumption, Eq.~\eqref{eq:mass_func} gives the companion mass for each adopted primary mass. We evaluated this relation for $M_1=0.1$--$12\,M_\odot$, using the baseline $f_M$ posteriors from the \texttt{ast} and \texttt{ast+rv} fits in Sect.~\ref{sect:baseline_mass}. At each fixed $M_1$, the shaded areas in Fig.~\ref{fig:m1_depencence} show the uncertainty in $M_2$ propagated from the mass-function posterior.

In the \texttt{ast+rv} solution, $M_1=2\,M_\odot$ gives $M_2=3.583^{+0.138}_{-0.121}\,M_\odot$, while $M_1=3\,M_\odot$ gives $M_2=4.274^{+0.154}_{-0.136}\,M_\odot$. A lower primary mass therefore implies a lower companion mass at the same mass function. The stripped-star interpretations \citep{2020A&A...633L...5I,2020A&A...639L...6S} favor lower primary masses than the value adopted by \citet{2019Natur.575..618L}. If the companion is a Be star, its light also displaces the photocenter from the primary. Assessing a luminous-companion model requires refitting the astrometry and RVs with the companion flux included in the forward model.

\subsection{Component masses with companion light\label{sect:lum_comp}}

When both stars contribute non-negligible flux, the photocentric orbit depends on the mass ratio $q=M_2/M_1$ and the \emph{Gaia} $G$-band flux ratio $f=\mathcal{F}_2/\mathcal{F}_1$. Define $\beta_q=q/(1+q)$ and $\beta_f=f/(1+f)$ as the companion fractions of the total mass and flux. For a relative semi-major axis $a_{\rm rel}$, the primary's semi-major axis is $a_1=\beta_q a_{\rm rel}$, and the signed photocentric semi-major axis is $a_{0,\rm signed}=(\beta_q-\beta_f)a_{\rm rel}$. The observed photocentric semi-major axis is $a_0=\left|a_{0,\rm signed}\right|$. The RVs trace the primary, and the astrometry traces the photocenter. Fitting both therefore requires $q$ and $f$ in addition to the orbital elements. Appendix~\ref{appx:lum_comp_model} gives the forward model under the luminous-companion assumption. Both luminous-companion fits adopted the same PZPO correction as the baseline dark-companion fits.

We fitted the astrometry and RVs with two mass-ratio priors. The broad-prior fit used uniform distributions $\beta_q,\beta_f\sim\mathcal{U}\left(\frac{0.1}{1.1},\frac{10}{11}\right)$, corresponding to $0.1<q,f<10$. The spectroscopy-informed fit used $q=4.7\pm0.4$ from \citet{2020A&A...639L...6S} with the same prior on $\beta_f$. Both fits retained the priors on all parameters shared with the baseline dark-companion \texttt{ast+rv} model (Table~\ref{tab:priors}). For each posterior sample, $a_{\rm rel}$, $\varpi$, and $P$ give the total mass through Kepler's third law. The mass ratio then gives the individual masses through Eq.~\eqref{eq:luminous_masses}, so the fit requires no separate primary-mass estimate.

\begin{deluxetable*}{ll|cc}
    \tablewidth{0pt}
    \tablecaption{Luminous-companion orbital solutions with different mass-ratio priors.\label{tab:luminous_solutions}}
    \tablehead{
        Parameter & Unit & Broad mass-ratio prior & Spectroscopy-informed prior
    }

    \tablecolumns{4}
    \startdata
    $a_0$ & mas & $0.120^{+0.017}_{-0.017}$ & $0.121^{+0.018}_{-0.018}$ \\
$a_1$ & mas & $0.197^{+0.027}_{-0.015}$ & $0.196^{+0.026}_{-0.015}$ \\
$a_{\rm rel}$ & mas & $0.301^{+0.169}_{-0.068}$ & $0.237^{+0.032}_{-0.019}$ \\
$q$ & --- & $2.084^{+3.258}_{-1.287}$ & $4.708^{+0.427}_{-0.376}$ \\
$f$ & --- & $0.315^{+0.265}_{-0.148}$ & $0.455^{+0.305}_{-0.197}$ \\
$f_M$ & $M_\odot$ & $0.490^{+0.230}_{-0.181}$ & $0.507^{+0.255}_{-0.191}$ \\
$M_1$ & $M_\odot$ & $2.456^{+13.535}_{-1.869}$ & $0.661^{+0.318}_{-0.143}$ \\
$M_2$ & $M_\odot$ & $5.193^{+8.101}_{-2.268}$ & $3.085^{+1.427}_{-0.586}$ \\
\hline
$F_2$ & --- & $24.166$ & $22.316$ \\
$\mathrm{BIC}$ & --- & $-185.451$ & $-185.740$ \\

    \enddata
\end{deluxetable*}

Two photocenter orientations can give the same observations. At fixed $\beta_q$, the simultaneous transformations $\beta_f\rightarrow2\beta_q-\beta_f$ and $\Omega\rightarrow\Omega+\pi$ preserve the astrometry and primary RVs if the transformed flux fraction lies within the physical and prior bounds. The two orientations correspond to the $q>f$ and $q<f$ branches (Appendix~\ref{appx:lum_comp_model}).

Spectroscopic estimates favor $q>f$. \citet{2020A&A...639L...6S} measured $q=4.7\pm0.4$ and estimated that the stripped primary and Be secondary contribute 55\% and 45\% of the $V$-band flux, respectively, giving $f_V=45/55$. The Be+stripped-star model of \citet{2021A&A...649A.167L} gives spectroscopic masses of $0.8\,M_\odot$ for the stripped star and $3.4\,M_\odot$ for the Be star, corresponding to $q\simeq4.3$. The Paschen-line velocities of \citet{2020ApJ...900...42L} imply $q\simeq4$--$8$ if the emission traces a disk around the companion. These mass-ratio and the flux ratio estimates motivated our choice of the $q>f$ branch. All 40,000 retained samples from each fit lie on this branch, and Table~\ref{tab:luminous_solutions} summarizes their posterior distributions.

\begin{figure}[!h]
    \centering
    \includegraphics[width=0.6\linewidth]{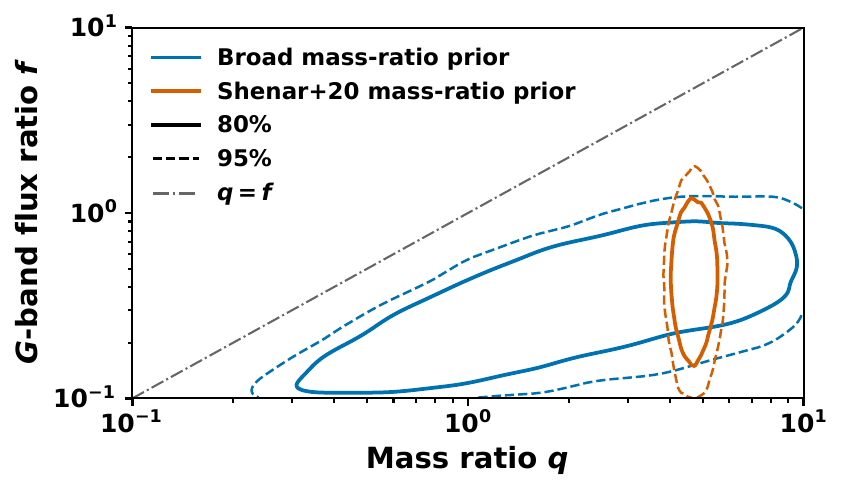}
    \caption{Posterior distributions of the mass ratio and $G$-band flux ratio. Blue contours show the broad-prior fit. Orange contours include the spectroscopic mass-ratio constraint of \citet{2020A&A...639L...6S}. Solid and dashed contours enclose 80\% and 95\% of the posterior probability, respectively. The dotted line marks $q=f$, where the photocenter coincides with the barycenter.}
    \label{fig:luminous_q_f}
\end{figure}

Both luminous-companion fits give similar primary and photocentric semi-major axes. But the mass function obtained from the luminous-companion model is significantly below that from the dark-companion model. The broad-prior fit gives $f_M=0.490^{+0.230}_{-0.181}\,M_\odot$, $M_1=2.456^{+13.535}_{-1.869}\,M_\odot$ and $M_2=5.193^{+8.101}_{-2.268}\,M_\odot$. Fig.~\ref{fig:luminous_q_f} shows the degeneracy between the mass and flux ratios. Different combinations of these ratios reproduce $a_0/a_1=|1-\beta_f/\beta_q|$ while allowing different relative semi-major axes, $a_{\rm rel}=a_1/\beta_q$. Since the total mass scales as $a_{\rm rel}^3$ at fixed parallax and period, this freedom produces broad component-mass distributions.

\begin{figure}[!h]
    \centering
    \includegraphics[width=0.6\linewidth]{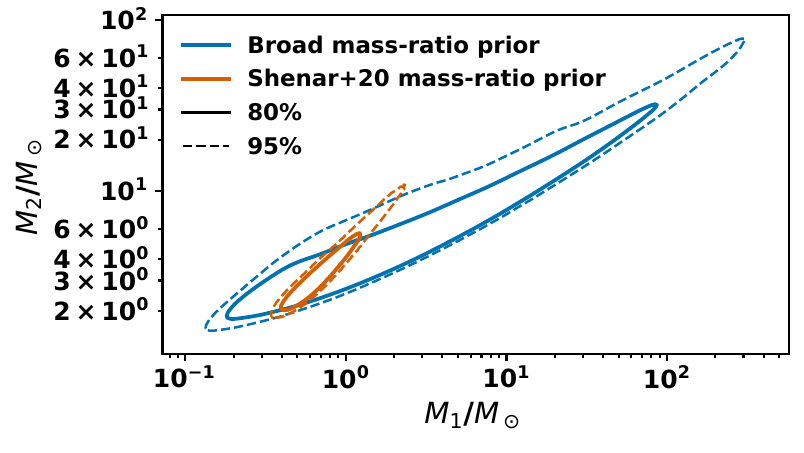}
    \caption{Joint posterior distributions of the primary and secondary masses from the luminous-companion \texttt{ast+rv} fits. Blue contours show the broad-prior fit, and orange contours show the fit incorporating the spectroscopic mass-ratio constraint of \citet{2020A&A...639L...6S}. Solid and dashed contours enclose 80\% and 95\% of the estimated posterior probability, respectively. Both masses were calculated from each orbital posterior sample using Eq.~\eqref{eq:luminous_masses}.}
    \label{fig:luminous_masses}
\end{figure}

The spectroscopic mass ratio constrains the relative semi-major axis to $a_{\rm rel}=0.237^{+0.032}_{-0.019}$\,mas. The corresponding mass function and masses are $f_M=0.507^{+0.255}_{-0.191}\,M_\odot$, $M_1=0.661^{+0.318}_{-0.143}\,M_\odot$ and $M_2=3.085^{+1.427}_{-0.586}\,M_\odot$, favoring a low-mass primary. The two component masses remain positively correlated in both fits (Fig.~\ref{fig:luminous_masses}). Under the broad prior, the joint posterior extends to higher values of both $M_1$ and $M_2$. The spectroscopic mass ratio concentrates the posterior at lower masses.

In the spectroscopy-informed fit, the $G$-band flux ratio has a central 90\% interval of $0.167<f<1.094$. For comparison, the $V$-band estimate of \citet{2020A&A...639L...6S} gives $0.45/0.55\approx0.82$, within that interval. Measuring the ratio in the \emph{Gaia} $G$ band would narrow the range of relative orbits compatible with the photocentric measurements and hence the mass range for each star.

\subsection{Implications for the nature of LB-1}

\emph{Gaia} DR4 epoch astrometry constrains the inclination that enters the spectroscopic mass function, allowing the interpretations of LB-1 to be examined. For the primary mass adopted by \citet{2019Natur.575..618L} and under the dark-companion assumption, the \texttt{ast+rv} orbital fit gives a companion near $7\,M_\odot$. This lies in the stellar-mass BH range, below the original estimate of approximately $68\,M_\odot$. Residual filtering and omission of the PZPO correction increase the median companion mass by 1.2\% and 3.6\%, respectively. Neither change alters this interpretation.

When the companion contributes light, the photocenter is displaced from the primary, and the joint fit yields masses for both stars. With the spectroscopic mass ratio, we obtain a primary mass of $0.66\,M_{\odot}$, consistent with a stripped star. Our fitted companion mass of $3.09\,M_\odot$ agrees within uncertainties with the spectroscopic mass of $3.4^{+3.5}_{-1.8}\,M_\odot$ that \citet{2021A&A...649A.167L} derived for the Be star. They also found that its luminosity was low for a classical Be star at the inferred temperature.

The optical and ultraviolet spectra give different constraints on the companion. \citet{2021A&A...649A.167L} found that the Be+stripped-star model better reproduced parts of the optical spectrum, while the B-star+BH model better reproduced the ultraviolet spectrum. Our results add constraints on the semi-major axis, inclination, and parallax to this comparison. At the masses and distance inferred from the orbital solution, stellar atmosphere and evolution models can predict the component spectra, absolute luminosities, and $G$-band flux ratio. Comparing these predictions with spectra and photometry would test whether the proposed stellar components can account for both the dynamical and spectroscopic observations.

Further observations can constrain the quantities that drive the remaining uncertainty in the component masses. RV measurements of both components would refine the mass ratio. An independently measured $G$-band flux ratio would then constrain the relative orbit and hence the individual masses. A joint analysis of the orbit and spectra could test whether a Be companion of the inferred mass can reproduce both the companion's spectrum and its flux contribution.  Together, these measurements would help distinguish between a luminous stellar companion and a BH in LB-1.

\section{Conclusion\label{sect:concl}}

We fitted dark- and luminous-companion models to the \emph{Gaia} DR4 epoch astrometry of LB-1 and 80 published RVs, accounting for the tentative parallax bias of approximately $-0.0568$\,mas provided in the DR4 catalog. Under the dark-companion assumption, the joint fit gives a physical parallax of $0.420^{+0.014}_{-0.015}$\,mas and a mass function of $f_M=1.475^{+0.098}_{-0.085}\,M_\odot$. Adopting the primary-mass constraint of \citet{2019Natur.575..618L}, we infer a companion mass of only $M_2=6.962^{+0.341}_{-0.361}\,M_\odot$, strongly disfavoring their original interpretation of LB-1 as hosting a $68\,M_\odot$ BH. Our $3\sigma$ upper mass limit of approximately $8\,M_\odot$ lies far below the lower limit of their 90\% confidence interval of $55\,\odot$.

In the \texttt{ast+rv} fit, residual filtering increases the median companion mass to $7.047\,M_\odot$, while omitting the PZPO correction increases it to $7.215\,M_\odot$. These changes amount to 1.2\% and 3.6\%, respectively, relative to the baseline solution. When the PZPO correction is omitted from both the single-star and orbital solutions, the DR4 catalog parallax is 0.046\,mas smaller than the joint orbital parallax. Simulations using the same scanning law yield a median parallax shift of -0.052\,mas when orbital motion is omitted, indicating that unmodeled orbital motion can account for the observed difference.

For a luminous companion, different combinations of mass and flux ratios reproduce the same photocentric orbit, leaving a wide range of component masses under the broad priors. With the spectroscopic mass-ratio constraint, the \texttt{ast+rv} fit gives $M_1=0.661^{+0.318}_{-0.143}\,M_\odot$ and $M_2=3.085^{+1.427}_{-0.586}\,M_\odot$. These masses favor a stripped primary and remain correlated. However, their allowed ranges depend on the priors of the mass ratio and the flux ratio. An independent $G$-band flux ratio would tighten both mass estimates. The component spectra and luminosities could then test whether a Be star at the inferred companion mass accounts for the observed light.

\begin{acknowledgments}

This work was supported by the National Key R\&D Program of China (Grant No. 2023YFA1607901), National Natural Science Foundation of China (NSFC) through grants 12673081, 12603104 and 12173069, the Talent Plan of Shanghai Branch, Chinese Academy of Sciences with No.CASSHB-QNPD-2023-016, the International Partnership Program of the Chinese Academy of Sciences (Grant No. 018GJHZ2025032FN). MGL support for this work comes from the Chinese Academy of Sciences President International Fellowship Initiative (PIFI) program, Grant No.2026PVA0235 (SHAO's Prof.s Zhaoxiang Qi, Shilong Liao hosts).

MGL, BB, and MC participation is also supported in part by Istituto Nazionale di Astrofisica (INAF) under special grant CUP C53C26001150005 (PI R. Drimmel) and the Agenzia Spaziale Italiana (ASI) through grants I/037/08/0, I/058/10/0, 2014-025-R.0, 2014-025-R.1.2015, 2018-24-HH.0 and 2025-10-HH.0 (PI M.G. Lattanzi from June 1, 2025 to May 31, 2026;
PI R. Drimmel sicne June 1, 2026 on) to INAF.

This work has made use of data from the European Space Agency mission \emph{Gaia}\footnote{\url{https://www.cosmos.esa.int/gaia}}, processed by the \textit{Gaia} Data Processing and Analysis Consortium (DPAC)\footnote{\url{https://www.cosmos.esa.int/web/gaia/dpac/consortium}}. Funding for the DPAC has been provided by national institutions, in particular the institutions participating in the \textit{Gaia} Multilateral Agreement.

We thank the developers and contributors of the following packages: \texttt{astropy} \citep{2022ApJ...935..167A}, \texttt{ArviZ} \citep{2026JOSS...11.9889M}, \texttt{corner} \citep{2016JOSS....1...24F}, \texttt{emcee} \citep{2013PASP..125..306F}, \texttt{IPython} \citep{2007CSE.....9c..21P}, \texttt{kima} \citep{2026A&A...714A.288B}, \texttt{matplotlib} \citep{2007CSE.....9...90H}, \texttt{numpy} \citep{harris2020array}, \texttt{Octofitter} \citep{2023AJ....166..164T}, \texttt{pandas} \citep{mckinney2010data}, \texttt{scipy} \citep{2020NatMe..17..261V}.

We used AI to improve the grammar, readability, and clarity of the manuscript.

\end{acknowledgments}

\begin{contribution}

SW developed the software, performed the data analysis, produced the figures, and wrote the original manuscript.
SL and MGL contributed to the conceptualization of the study, derived the methodology, provided scientific guidance, and participated in the interpretation of the results.
SL secured the funding supporting this work.
MC encouraged the continuation of the investigation of LB-1 as a representative of a population of relatively short-period binaries that may escape astrometric detection, as illustrated by the case of LB-1, and that could play an important role in the evolution of the Milky Way disk.
BB reviewed the estimation methods employed in the study and assessed the statistical properties of the resulting estimates.
MGL validated the quality and interpretation of the data.
ZQ provided overall supervision of the project.
All authors reviewed and edited the manuscript.

\end{contribution}

\bibliography{ref}{}
\bibliographystyle{aasjournalv7.1}

\appendix
\section{Orbital fitting procedure\label{appx:orb_fit}}

The astrometric and RV models share the Keplerian elements. The parallax relates the angular semi-major axis to the physical semi-major axis. When the companion contributes light, the mass and flux ratios relate the primary's orbit traced by the RVs to the photocentric orbit measured by the astrometry.

\subsection{Likelihood and residual weighting\label{appx:likelihood}}

For each dataset in a baseline fit, we added the corresponding astrometric or RV jitter in quadrature to the formal uncertainties,
\begin{align}
    s_{{\rm AL},j}^2=\sigma_{{\rm AL},j}^2+J_{\rm AL}^2,\qquad
    s_{{\rm RV},j}^2=\sigma_{{\rm RV},j}^2+J_{\rm RV}^2.
    \label{eq:effective_variances}
\end{align}
For independent observations $y_j$ and predictions $p_j(\boldsymbol\Theta)$, the log likelihood is
\begin{align}
    \ln\mathcal L=-\frac{1}{2}\sum_{d}\sum_{j\in d}
    \left\{\frac{\left[y_j-p_j(\boldsymbol\Theta)\right]^2}{s_j^2}+\ln(2\pi s_j^2)\right\},
    \label{eq:log_likelihood}
\end{align}
where $d$ indexes the datasets included in the fit. The \texttt{ast} model uses astrometry, \texttt{rv} uses RVs, and \texttt{ast+rv} uses both. The same variances enter the standardized residuals in Eq.~\ref{eq:residual_clip}.

We report the goodness-of-fit statistic $F_2$ and the Bayesian information criterion (BIC). From the raw chi-square $\chi^2_{\rm raw}=\sum_j[(y_j-p_j)/\sigma_j]^2$, we calculated $F_2=\sqrt{9\nu/2}[(\chi^2_{\rm raw}/\nu)^{1/3}+2/(9\nu)-1]$. Here $\nu$ is the number of observations minus the number of free parameters in the predicted positions or RVs. Jitter parameters enter only the observational variances and are excluded from this count.

In $\mathrm{BIC}=k\ln N-2\ln\mathcal{L}_{\max}$, $k$ counts all free parameters, including jitter. For the Bayesian fits, we estimated $\ln\mathcal{L}_{\max}$ from the highest log-likelihood among the retained samples, using the effective variances in Eq.~\eqref{eq:log_likelihood}. For the \texttt{5p} fit, we evaluated the Gaussian likelihood at the weighted least-squares solution using the formal AL uncertainties and adopted $k=5$.

\subsection{Priors and sampling}

Table~\ref{tab:priors} lists the priors used in the Bayesian orbital fits. The proper-motion and parallax priors are centered on the \emph{Gaia} DR4 catalog values. The prior on the physical parallax is centered on $\varpi_{\rm DR4}-\varpi_{\rm zp}=0.3754$\,mas. For the PZPO-uncorrected fits, the prior is centered on the catalog parallax $\varpi_{\rm DR4}=0.3186$\,mas. We use the same broad prior widths in both cases. The period prior is centered on the spectroscopic result of \citet{2019Natur.575..618L}. The \texttt{5p} solution was obtained by weighted least squares without priors and the jitter.

We write $\mathcal N(\mu,\sigma)$ for a normal distribution with mean $\mu$ and standard deviation $\sigma$, and $\mathcal N_T(\mu,\sigma;\ l,u)$ for its truncation to $[l,u]$. The symbols $\mathcal U$ and $\mathcal{LU}$ denote uniform and log-uniform distributions. The modified log-uniform distribution $\mathcal{MLU}(l,r,u)$ supports $[l,u]$ and a transition at $r$ \citep{2026A&A...714A.288B}. The uniform angular priors are periodic.

\begin{deluxetable*}{ll|ll}
    \tablewidth{0pt}
    \tablecaption{Prior distributions.\label{tab:priors}}
    \tablehead{Parameter & Unit & Prior & Applicable models}
    \startdata
    $\Delta\alpha^\ast,\Delta\delta$ & mas & $\mathcal N(0,5)$ & \texttt{ast}, \texttt{ast+rv}\\
    $\mu_{\alpha^\ast}$ & mas/yr & $\mathcal N(0.1249,5)$ & \texttt{ast}, \texttt{ast+rv}\\
    $\mu_\delta$ & mas/yr & $\mathcal N(-1.8884,5)$ & \texttt{ast}, \texttt{ast+rv}\\
    $\varpi$ & mas & $\mathcal N_T(0.3754,0.5;\ 0,2)$ & \texttt{ast}, \texttt{ast+rv}\\
    $J_{\rm AL}$ & mas & $\mathcal{MLU}(0,0.01,10)$ & \texttt{ast}, \texttt{ast+rv}\\
    \hline
    $P$ & day & $\mathcal N_T(78.9,20;\ 0,200)$ & \texttt{ast}, \texttt{rv}, \texttt{ast+rv}\\
    $a_0$ & mas & $\mathcal{LU}(0.01,10)$ & \texttt{ast}, \texttt{ast+rv}\\
    $\cos i$ & --- & $\mathcal U(-1,1)$ & \texttt{ast}, \texttt{ast+rv}\\
    $e$ & --- & $\mathcal N_T(0.03,0.1;\ 0,1)$ & \texttt{ast}, \texttt{rv}, \texttt{ast+rv}\\
    $\Omega$ & rad & $\mathcal U(0,\pi)$ & \texttt{ast}\\
    $\Omega$ & rad & $\mathcal U(0,2\pi)$ & \texttt{ast+rv}\\
    $\omega,\phi$ & rad & $\mathcal U(0,2\pi)$ & \texttt{rv}\\
    \hline
    $K_1$ & km/s & $\mathcal{LU}(0.1,100)$ & \texttt{rv}\\
    $\gamma$ & km/s & $\mathcal U(25,35)$ & \texttt{rv}, \texttt{ast+rv}\\
    $J_{\rm RV}$ & km/s & $\mathcal U(0,5)$ & \texttt{rv}, \texttt{ast+rv}\\
    \enddata
\end{deluxetable*}

For the \texttt{rv} model, we sampled $P,K_1,e,\omega,\phi,\gamma,J_{\rm RV}$ directly. In \texttt{ast+rv}, the RV semi-amplitude $K_1$ is determined from the astrometric orbital elements through Eq.~\eqref{eq:rv_amplitude}. In all baseline orbital fits, the physical parallax $\varpi$ enters the conversion from angular to physical semi-major axis and the prediction of $K_1$, while the AL parallax contribution is $(\varpi+\varpi_{\rm zp})\Pi_j$. We set $\varpi_{\rm zp}=0$ for the uncorrected fits discussed in Sects.~\ref{sect:pzpo} and \ref{sect:orb_plx_diff}.

For the \texttt{ast} and \texttt{ast+rv} models, we sampled the mean longitude $\lambda\equiv\phi+\omega$ at the reference epoch with a circular prior $\mathcal{U}(0,2\pi)$. This combination of $\omega,\phi$ remains well determined near zero eccentricity \citep{2009MNRAS.396.1737P}. We parameterized eccentricity and the direction of periastron by $\sqrt{e}\cos\omega$ and $\sqrt{e}\sin\omega$, each with a $\mathcal{U}(-1,1)$ prior, to sample nearly circular orbits \citep{2013PASP..125...83E}.

In astrometry alone, $(\Omega,\omega)\rightarrow(\Omega+\pi,\omega+\pi)$ leaves the projected orbit unchanged. We therefore used $\Omega\in[0,\pi)$ for \texttt{ast}. In \texttt{ast+rv}, the RVs distinguish the line-of-sight direction of motion, so we used $\Omega\in[0,2\pi)$. We fitted the \texttt{rv}, \texttt{ast}, and \texttt{ast+rv} models with \texttt{Octofitter} \citep{2023AJ....166..164T}. Each fit yielded 40,000 retained samples from eight runs of 5,000 samples, with an additional 2,000 warm-up steps.

\subsection{Luminous-companion model\label{appx:lum_comp_model}}

For a luminous companion, we sampled the relative semi-major axis $a_{\rm rel}=a_1+a_2$ together with the companion's fractions of the mass and flux. These fractions are related to the mass and flux ratios by
\begin{align}
    q=\frac{M_2}{M_1},\qquad f=\frac{\mathcal{F}_2}{\mathcal{F}_1},\qquad
    \beta_q=\frac{q}{1+q},\qquad \beta_f=\frac{f}{1+f}.
    \label{eq:luminous_fractions}
\end{align}
The relative angular semi-major axis determines the primary and photocentric semi-major axes
\begin{align}
    a_1=\beta_q a_{\rm rel},\qquad
    a_{0,\rm signed}=(\beta_q-\beta_f)a_{\rm rel},\qquad
    a_0=|a_{0,\rm signed}|.
    \label{eq:photocenter}
\end{align}
For the astrometric orbit, we inserted $a=a_{0,\rm signed}$ into the Thiele--Innes expressions given in Eqs.~35--38 of \citet{2009ApJS..182..205W}. For the primary RVs, we used $a_1=\beta_q a_{\rm rel}$ in Eq.~\eqref{eq:rv_amplitude}. The two semi-major axes satisfy
\begin{align}
    \frac{a_0}{a_1}=\left|1-\frac{\beta_f}{\beta_q}\right|.
    \label{eq:luminous_scale_ratio}
\end{align}
At $q=f$, the photocenter coincides with the barycenter. For $q>f$ it follows the primary's orbital orientation, while for $q<f$ that orientation is reversed. At fixed $\beta_q$, the transformation $\beta_f\rightarrow2\beta_q-\beta_f$ changes the sign of $a_{0,\rm signed}$. Adding $\pi$ to $\Omega$ restores the original projected orbit and leaves the primary RVs unchanged. The combined transformation preserves the astrometry and primary RVs wherever the transformed $\beta_f$ is physically allowed and within the prior bounds. Nevertheless, all samples in our fits satisfy $q>f$. For both luminous fits, we evaluated $f_M$ from Eq.~\eqref{eq:mass_func} for each posterior sample.

Both luminous fits used the prior $a_{\rm rel}\sim\mathcal{LU}(0.01,10)$\,mas. The other shared parameters follow the \texttt{ast+rv} model priors in Table~\ref{tab:priors}. In the broad-prior fit, the mass and light fractions have independent uniform distributions:
\begin{align}
    \beta_q,\beta_f\sim\mathcal U(1/11,10/11).
    \label{eq:luminous_broad_prior}
\end{align}
These bounds give $0.1<q,f<10$. Extending the fraction priors to $\mathcal{U}(0,1)$ would allow $q,f$ to range from 0 to $\infty$, with long tails in both ratios.

The fit incorporating the spectroscopic mass ratio retained the flux fraction prior and replaced the mass fraction prior with
\begin{align}
    \beta_q\sim\mathcal N_T\left(\frac{4.7}{5.7},\frac{0.4}{5.7^2};\ 0,1\right)
    \label{eq:luminous_q_prior}
\end{align}
We obtained the standard deviation by propagating the published uncertainty in $q=4.7\pm0.4$ \citep{2020A&A...639L...6S}. Both fits started near the values reported by \citet{2020A&A...639L...6S}, $q=4.7,f=45/55$, corresponding to $\beta_q=4.7/5.7$ and $\beta_f=0.45$. We did not fix the flux fraction at 0.45 or impose a narrow prior around 0.45 because the flux ratio was provided in the $V$-band in \citet{2020A&A...639L...6S}, which is not identical to the \emph{Gaia} $G$-band.

For each posterior sample, the relative orbit gives
\begin{align}
    \frac{M_{\rm tot}}{M_\odot}
    =\frac{(a_{\rm rel}/\varpi)^3}{(P/\mathrm{yr})^2},\qquad
    M_1=(1-\beta_q)M_{\rm tot},\qquad M_2=\beta_q M_{\rm tot},
    \label{eq:luminous_masses}
\end{align}
where $\varpi$ denotes the physical parallax. Table~\ref{tab:luminous_solutions} summarizes the component masses calculated from these expressions. Fig.~\ref{fig:luminous_masses} shows their joint distributions.

\section{Iteration history\label{appx:iter_history}}

Table~\ref{tab:iter_history} records the fits after each round of filtering in Sect.~\ref{sect:iter}. The input columns give the baseline solutions from Table~\ref{tab:orb_sol}. Each subsequent column gives the refit after removing measurements that exceeded $|z_j|>3$ in the preceding round.

\clearpage
\begin{deluxetable*}{ll|ccc|cccccc}
    \rotate
    \tabletypesize{\footnotesize}
    \tablewidth{0pt}
    \tablecaption{
        Orbital solutions and observation counts during
        iterative filtering.
        \label{tab:iter_history}
    }

    \tablehead{
        \multirow{2}{*}{Parameter} & \multirow{2}{*}{Unit} & \multicolumn{3}{c|}{\texttt{ast} solutions} & \multicolumn{6}{c}{\texttt{ast+rv} solutions}\\
        \cline{3-5}\cline{6-11} & & Input & Round 1 & Round 2 & Input & Round 1 & Round 2 & Round 3 & Round 4 & Round 5
    }

    \tablecolumns{11}
    \startdata
    $N_{\rm AL}$ & --- & 530 & 521 & 513 & 530 & 520 & 517 & 516 & 513 & 512 \\
$N_{\rm RV}$ & --- & --- & --- & --- & 80 & 77 & 76 & 76 & 76 & 76 \\
$\Delta\alpha^{\ast}$ & mas & $0.011^{+0.017}_{-0.018}$ & $0.020^{+0.016}_{-0.016}$ & $0.025^{+0.015}_{-0.015}$ & $-0.002^{+0.013}_{-0.013}$ & $0.004^{+0.011}_{-0.012}$ & $0.006^{+0.011}_{-0.011}$ & $0.008^{+0.011}_{-0.011}$ & $0.009^{+0.011}_{-0.011}$ & $0.008^{+0.010}_{-0.010}$ \\
$\Delta\delta$ & mas & $-0.038^{+0.011}_{-0.011}$ & $-0.033^{+0.011}_{-0.011}$ & $-0.027^{+0.010}_{-0.010}$ & $-0.046^{+0.008}_{-0.008}$ & $-0.041^{+0.007}_{-0.007}$ & $-0.040^{+0.007}_{-0.007}$ & $-0.038^{+0.007}_{-0.007}$ & $-0.035^{+0.007}_{-0.007}$ & $-0.034^{+0.007}_{-0.007}$ \\
$\mu_{\alpha^{\ast}}$ & mas/yr & $0.119^{+0.010}_{-0.010}$ & $0.128^{+0.009}_{-0.009}$ & $0.127^{+0.008}_{-0.008}$ & $0.115^{+0.009}_{-0.009}$ & $0.121^{+0.008}_{-0.008}$ & $0.120^{+0.008}_{-0.008}$ & $0.120^{+0.008}_{-0.008}$ & $0.120^{+0.007}_{-0.007}$ & $0.121^{+0.007}_{-0.007}$ \\
$\mu_\delta$ & mas/yr & $-1.882^{+0.007}_{-0.007}$ & $-1.875^{+0.006}_{-0.006}$ & $-1.877^{+0.006}_{-0.006}$ & $-1.880^{+0.007}_{-0.006}$ & $-1.875^{+0.006}_{-0.006}$ & $-1.875^{+0.006}_{-0.006}$ & $-1.876^{+0.006}_{-0.006}$ & $-1.876^{+0.005}_{-0.005}$ & $-1.876^{+0.005}_{-0.005}$ \\
$\varpi$ & mas & $0.421^{+0.015}_{-0.015}$ & $0.416^{+0.013}_{-0.013}$ & $0.414^{+0.012}_{-0.012}$ & $0.420^{+0.014}_{-0.015}$ & $0.413^{+0.013}_{-0.013}$ & $0.414^{+0.012}_{-0.012}$ & $0.410^{+0.012}_{-0.012}$ & $0.408^{+0.012}_{-0.012}$ & $0.407^{+0.012}_{-0.012}$ \\
$J_{\rm AL}$ & mas & $0.102^{+0.005}_{-0.005}$ & $0.081^{+0.005}_{-0.005}$ & $0.072^{+0.005}_{-0.005}$ & $0.103^{+0.005}_{-0.005}$ & $0.082^{+0.005}_{-0.005}$ & $0.079^{+0.005}_{-0.005}$ & $0.077^{+0.005}_{-0.005}$ & $0.074^{+0.005}_{-0.005}$ & $0.072^{+0.005}_{-0.005}$ \\
\hline
$P$ & day & $78.761^{+0.261}_{-0.288}$ & $78.951^{+0.213}_{-0.237}$ & $78.932^{+0.211}_{-0.230}$ & $78.806^{+0.016}_{-0.016}$ & $78.797^{+0.012}_{-0.012}$ & $78.781^{+0.011}_{-0.011}$ & $78.781^{+0.011}_{-0.011}$ & $78.781^{+0.011}_{-0.011}$ & $78.781^{+0.011}_{-0.011}$ \\
$\phi$ & rad & $4.107^{+2.006}_{-1.911}$ & $3.068^{+1.981}_{-2.091}$ & $3.418^{+1.696}_{-1.762}$ & $5.055^{+0.716}_{-0.587}$ & $5.224^{+1.220}_{-0.986}$ & $6.106^{+1.308}_{-1.543}$ & $6.103^{+1.305}_{-1.553}$ & $6.071^{+1.296}_{-1.566}$ & $6.102^{+1.310}_{-1.586}$ \\
$e$ & --- & $0.075^{+0.076}_{-0.051}$ & $0.072^{+0.073}_{-0.049}$ & $0.075^{+0.075}_{-0.052}$ & $0.011^{+0.007}_{-0.007}$ & $0.004^{+0.004}_{-0.003}$ & $0.003^{+0.003}_{-0.002}$ & $0.003^{+0.003}_{-0.002}$ & $0.003^{+0.003}_{-0.002}$ & $0.003^{+0.003}_{-0.002}$ \\
$a_0$ & mas & $0.113^{+0.022}_{-0.022}$ & $0.111^{+0.019}_{-0.018}$ & $0.106^{+0.018}_{-0.016}$ & $0.172^{+0.007}_{-0.007}$ & $0.171^{+0.006}_{-0.006}$ & $0.171^{+0.006}_{-0.006}$ & $0.169^{+0.006}_{-0.006}$ & $0.168^{+0.006}_{-0.006}$ & $0.168^{+0.006}_{-0.006}$ \\
$\omega$ & rad & $0.378^{+1.892}_{-1.986}$ & $1.096^{+2.038}_{-2.024}$ & $1.011^{+1.752}_{-1.725}$ & $2.611^{+0.587}_{-0.719}$ & $2.433^{+0.989}_{-1.223}$ & $1.534^{+1.544}_{-1.311}$ & $1.536^{+1.553}_{-1.306}$ & $1.567^{+1.567}_{-1.297}$ & $1.538^{+1.588}_{-1.310}$ \\
$\cos i$ & --- & $-0.599^{+0.137}_{-0.186}$ & $-0.697^{+0.133}_{-0.168}$ & $-0.713^{+0.132}_{-0.160}$ & $-0.356^{+0.050}_{-0.047}$ & $-0.384^{+0.042}_{-0.040}$ & $-0.379^{+0.042}_{-0.039}$ & $-0.374^{+0.042}_{-0.040}$ & $-0.373^{+0.042}_{-0.039}$ & $-0.379^{+0.041}_{-0.038}$ \\
$\Omega$\tablenotemark{a} & rad & $1.516^{+0.242}_{-0.210}$ & $1.507^{+0.294}_{-0.253}$ & $1.617^{+0.323}_{-0.270}$ & $4.667^{+0.065}_{-0.065}$ & $4.715^{+0.058}_{-0.057}$ & $4.712^{+0.058}_{-0.057}$ & $4.708^{+0.057}_{-0.057}$ & $4.718^{+0.058}_{-0.056}$ & $4.719^{+0.056}_{-0.055}$ \\
\hline
$\gamma$ & km/s & --- & --- & --- & $29.160^{+0.257}_{-0.246}$ & $28.936^{+0.210}_{-0.180}$ & $28.741^{+0.138}_{-0.117}$ & $28.742^{+0.139}_{-0.119}$ & $28.741^{+0.137}_{-0.117}$ & $28.742^{+0.137}_{-0.119}$ \\
$J_{\rm RV}$ & km/s & --- & --- & --- & $1.386^{+0.284}_{-0.261}$ & $0.546^{+0.257}_{-0.279}$ & $0.211^{+0.220}_{-0.151}$ & $0.211^{+0.219}_{-0.150}$ & $0.212^{+0.220}_{-0.151}$ & $0.214^{+0.219}_{-0.152}$ \\
\hline
$f_M$ & $M_\odot$ & $0.416^{+0.285}_{-0.195}$ & $0.410^{+0.249}_{-0.165}$ & $0.360^{+0.206}_{-0.136}$ & $1.475^{+0.098}_{-0.085}$ & $1.522^{+0.089}_{-0.080}$ & $1.514^{+0.088}_{-0.077}$ & $1.504^{+0.085}_{-0.076}$ & $1.503^{+0.086}_{-0.076}$ & $1.513^{+0.084}_{-0.075}$ \\
$M_2$\tablenotemark{b} & $M_\odot$ & $3.910^{+1.022}_{-0.903}$ & $3.892^{+0.909}_{-0.763}$ & $3.683^{+0.813}_{-0.678}$ & $6.962^{+0.341}_{-0.361}$ & $7.068^{+0.330}_{-0.361}$ & $7.049^{+0.330}_{-0.355}$ & $7.028^{+0.323}_{-0.352}$ & $7.026^{+0.321}_{-0.356}$ & $7.047^{+0.322}_{-0.353}$ \\
$q$\tablenotemark{b} & --- & $0.483^{+0.125}_{-0.112}$ & $0.481^{+0.111}_{-0.094}$ & $0.455^{+0.099}_{-0.083}$ & $0.855^{+0.045}_{-0.038}$ & $0.867^{+0.045}_{-0.037}$ & $0.865^{+0.044}_{-0.037}$ & $0.862^{+0.044}_{-0.036}$ & $0.862^{+0.044}_{-0.036}$ & $0.865^{+0.044}_{-0.036}$ \\
\hline
$F_2$ & --- & $20.734$ & $14.893$ & $12.190$ & $23.983$ & $15.575$ & $13.641$ & $13.276$ & $12.397$ & $11.895$ \\
$\mathrm{BIC}$ & --- & $-576.838$ & $-700.409$ & $-760.511$ & $-190.767$ & $-372.552$ & $-416.452$ & $-424.359$ & $-443.939$ & $-451.748$ \\

    \enddata

    \tablecomments{All fits adopt the same PZPO correction as the baseline orbital solutions.}
    \tablenotetext{a}{The longitude of the ascending node $\Omega$ spans $[0,\pi)$ in \texttt{ast} and $[0,2\pi)$ in \texttt{ast+rv}.}
    \tablenotetext{b}{The estimates of the secondary mass $M_2$ and the mass ratio $q$ use the primary mass distribution of \citet{2019Natur.575..618L} under the dark-companion assumption $a_1=a_0$.}
\end{deluxetable*}
\clearpage

\section{Orbital posterior distributions\label{appx:posteriors}}

\begin{figure}[!h]
    \centering
    \includegraphics[width=\linewidth]{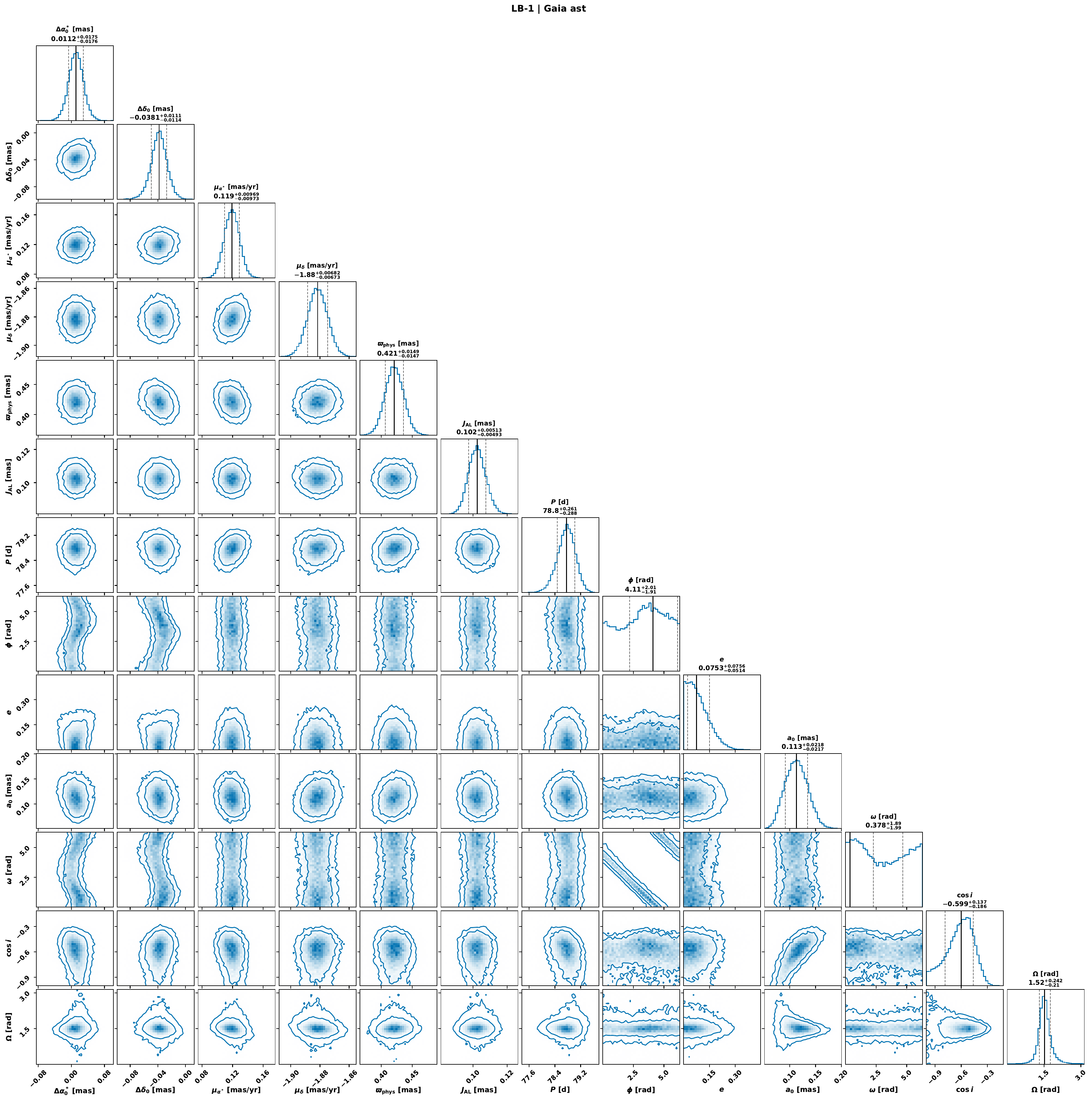}
    \caption{Posterior distributions for the baseline \texttt{ast} solution in Table~\ref{tab:orb_sol}.}
    \label{fig:corner_ast}
\end{figure}

\begin{figure}[!h]
    \centering
    \includegraphics[width=\linewidth]{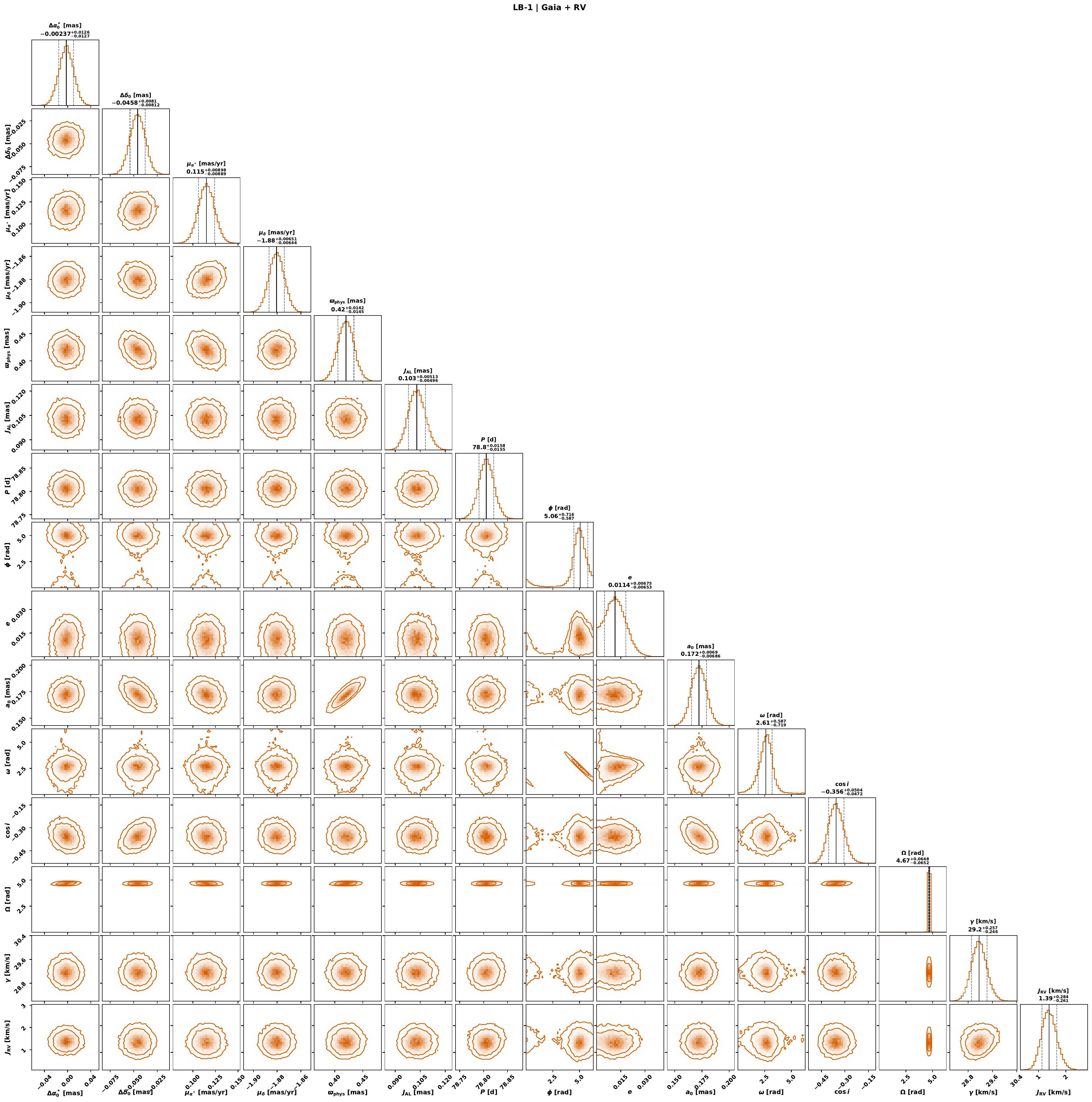}
    \caption{Posterior distributions for the baseline \texttt{ast+rv} solution in Table~\ref{tab:orb_sol}.}
    \label{fig:corner_astrv}
\end{figure}

Figs.~\ref{fig:corner_ast} and \ref{fig:corner_astrv} show the baseline \texttt{ast} and \texttt{ast+rv} posteriors. Both show the correlation between semi-major axis and inclination and the correlation between $\omega$ and $\phi$ at low eccentricity. The \texttt{ast+rv} fit constrains the orbital elements more tightly.

\section{Robustness check\label{appx:robust_check}}

We repeated the baseline dark-companion \texttt{ast} and \texttt{ast+rv} fits with \texttt{emcee} \citep{2013PASP..125..306F} and \texttt{kima} \citep{2026A&A...714A.288B}. All three implementations used the same data, forward models, priors, and likelihood as the corresponding baseline fit (Appendix~\ref{appx:orb_fit}), with the PZPO fixed at -0.0568\,mas. For \texttt{emcee}, we ran 64 walkers for 50,000 steps, discarded the first 5,000 steps as burn-in, and retained every 25th step. For \texttt{kima}, we used \texttt{steps=100000} and \texttt{save\_interval=2200}.

Table~\ref{tab:robustness_check} compares the posterior medians and central 68\% intervals obtained with the three sampling algorithms. We calculated $F_2$ and BIC as described in Appendix~\ref{appx:likelihood}. The three samplers give consistent estimates of the parallax, photocentric semi-major axis, inclination, and companion mass. The spread of median companion masses is small compared with the width of the individual credible intervals.

The largest differences in the \texttt{ast} fits occur in $\phi$ and $\omega$. At low eccentricity, the data constrain their sum, the mean longitude at the reference epoch, more tightly than either angle individually.

\begin{deluxetable*}{ll|ccc|ccc}
    \tabletypesize{\small}
    \tablewidth{0pt}
    \tablecaption{
        Baseline orbital solutions from three sampling algorithms.
        \label{tab:robustness_check}
    }

    \tablehead{
        \multirow{2}{*}{Parameter} & \multirow{2}{*}{Unit} & \multicolumn{3}{c|}{\texttt{ast}} & \multicolumn{3}{c}{\texttt{ast+rv}} \\
        \cline{3-5}\cline{6-8} & & \texttt{emcee} & \texttt{kima} & \texttt{octofitter} & \texttt{emcee} & \texttt{kima} & \texttt{octofitter}
    }

    \tablecolumns{8}
    \startdata
    $\Delta\alpha^{\ast}$ & mas & $0.017^{+0.016}_{-0.015}$ & $0.011^{+0.017}_{-0.017}$ & $0.011^{+0.017}_{-0.018}$ & $-0.002^{+0.013}_{-0.013}$ & $-0.002^{+0.010}_{-0.011}$ & $-0.002^{+0.013}_{-0.013}$ \\
$\Delta\delta$ & mas & $-0.042^{+0.010}_{-0.011}$ & $-0.039^{+0.011}_{-0.011}$ & $-0.038^{+0.011}_{-0.011}$ & $-0.046^{+0.008}_{-0.008}$ & $-0.046^{+0.008}_{-0.007}$ & $-0.046^{+0.008}_{-0.008}$ \\
$\mu_{\alpha^{\ast}}$ & mas/yr & $0.119^{+0.010}_{-0.010}$ & $0.119^{+0.009}_{-0.009}$ & $0.119^{+0.010}_{-0.010}$ & $0.115^{+0.009}_{-0.009}$ & $0.116^{+0.008}_{-0.008}$ & $0.115^{+0.009}_{-0.009}$ \\
$\mu_\delta$ & mas/yr & $-1.882^{+0.007}_{-0.007}$ & $-1.881^{+0.006}_{-0.007}$ & $-1.882^{+0.007}_{-0.007}$ & $-1.880^{+0.006}_{-0.007}$ & $-1.880^{+0.005}_{-0.006}$ & $-1.880^{+0.007}_{-0.006}$ \\
$\varpi$ & mas & $0.421^{+0.015}_{-0.015}$ & $0.421^{+0.014}_{-0.014}$ & $0.421^{+0.015}_{-0.015}$ & $0.420^{+0.014}_{-0.014}$ & $0.418^{+0.012}_{-0.020}$ & $0.420^{+0.014}_{-0.015}$ \\
$J_{\rm AL}$ & mas & $0.102^{+0.005}_{-0.005}$ & $0.102^{+0.005}_{-0.005}$ & $0.102^{+0.005}_{-0.005}$ & $0.103^{+0.005}_{-0.005}$ & $0.103^{+0.005}_{-0.004}$ & $0.103^{+0.005}_{-0.005}$ \\
\hline
$P$ & day & $78.735^{+0.267}_{-0.283}$ & $78.759^{+0.261}_{-0.276}$ & $78.761^{+0.261}_{-0.288}$ & $78.806^{+0.016}_{-0.015}$ & $78.806^{+0.014}_{-0.015}$ & $78.806^{+0.016}_{-0.016}$ \\
$\phi$ & rad & $5.312^{+0.650}_{-0.641}$ & $4.145^{+2.082}_{-1.930}$ & $4.107^{+2.006}_{-1.911}$ & $5.007^{+0.608}_{-0.557}$ & $5.718^{+0.943}_{-1.073}$ & $5.055^{+0.716}_{-0.587}$ \\
$e$ & --- & $0.076^{+0.073}_{-0.051}$ & $0.075^{+0.075}_{-0.051}$ & $0.075^{+0.076}_{-0.051}$ & $0.012^{+0.007}_{-0.006}$ & $0.009^{+0.006}_{-0.007}$ & $0.011^{+0.007}_{-0.007}$ \\
$a_0$ & mas & $0.112^{+0.022}_{-0.021}$ & $0.113^{+0.021}_{-0.022}$ & $0.113^{+0.022}_{-0.022}$ & $0.172^{+0.007}_{-0.007}$ & $0.173^{+0.005}_{-0.011}$ & $0.172^{+0.007}_{-0.007}$ \\
$\omega$ & rad & $5.445^{+0.587}_{-0.682}$ & $0.293^{+1.872}_{-2.066}$ & $0.378^{+1.892}_{-1.986}$ & $2.659^{+0.559}_{-0.610}$ & $1.951^{+1.090}_{-0.950}$ & $2.611^{+0.587}_{-0.719}$ \\
$\cos i$ & --- & $-0.607^{+0.139}_{-0.183}$ & $-0.593^{+0.128}_{-0.185}$ & $-0.599^{+0.137}_{-0.186}$ & $-0.356^{+0.050}_{-0.047}$ & $-0.369^{+0.065}_{-0.041}$ & $-0.356^{+0.050}_{-0.047}$ \\
$\Omega$ & rad & $1.498^{+0.224}_{-0.227}$ & $1.519^{+0.233}_{-0.201}$ & $1.516^{+0.242}_{-0.210}$ & $4.666^{+0.065}_{-0.064}$ & $4.664^{+0.053}_{-0.058}$ & $4.667^{+0.065}_{-0.065}$ \\
\hline
$\gamma$ & km/s & --- & --- & --- & $29.158^{+0.255}_{-0.247}$ & $29.160^{+0.230}_{-0.191}$ & $29.160^{+0.257}_{-0.246}$ \\
$J_{\rm RV}$ & km/s & --- & --- & --- & $1.382^{+0.283}_{-0.262}$ & $1.382^{+0.306}_{-0.209}$ & $1.386^{+0.284}_{-0.261}$ \\
\hline
$f_M$ & $M_\odot$ & $0.403^{+0.283}_{-0.183}$ & $0.423^{+0.279}_{-0.203}$ & $0.416^{+0.285}_{-0.195}$ & $1.474^{+0.099}_{-0.085}$ & $1.498^{+0.092}_{-0.100}$ & $1.475^{+0.098}_{-0.085}$ \\
$M_2$ & $M_\odot$ & $3.867^{+1.020}_{-0.876}$ & $3.933^{+1.009}_{-0.939}$ & $3.910^{+1.022}_{-0.903}$ & $6.959^{+0.341}_{-0.360}$ & $7.003^{+0.340}_{-0.369}$ & $6.962^{+0.341}_{-0.361}$ \\
$q$ & --- & $0.477^{+0.125}_{-0.107}$ & $0.486^{+0.123}_{-0.116}$ & $0.483^{+0.125}_{-0.112}$ & $0.854^{+0.046}_{-0.037}$ & $0.859^{+0.045}_{-0.038}$ & $0.855^{+0.045}_{-0.038}$ \\
\hline
$F_2$ & --- & $20.726$ & $20.678$ & $20.734$ & $23.503$ & $24.125$ & $23.983$ \\
$\mathrm{BIC}$ & --- & $-576.805$ & $-577.524$ & $-576.838$ & $-191.738$ & $-190.277$ & $-190.767$ \\

    \enddata
\end{deluxetable*}

\end{document}